\PassOptionsToPackage{hyphens}{url}
\ifdefined\newcounteralias
  \makeatletter
  \AddToHook{package/thm-autoref/after}{%
    \IfPackageAtLeastTF{thm-autoref}{2023/05/05}{}{\let\thmt@autorefsetup\relax}}
  \makeatother
\fi
\documentclass[a4paper,USenglish,cleveref,thm-restate]{lipics-v2021}
\usepackage{tikz}
\AddToHook{env/example/end}{\qed}
\usetikzlibrary{arrows.meta,positioning}
\tikzset{
  petrinet/.style={scale=.9,transform shape},
  histogram/.style={font=\small,x=9mm,y=9mm},
  pnplace/.style={circle,draw,thick,minimum size=8mm,inner sep=0pt},
  pntrans/.style={rectangle,draw,thick,fill=black!15,
    minimum width=3mm,minimum height=7mm,inner sep=0pt},
  pnarc/.style={-{Stealth[length=2mm]},thick},
  pntoken/.style={circle,draw=black!45,minimum size=5.8mm,
    inner sep=0pt,font=\scriptsize,fill=datum#1,text=datum#1!38!black},
  pnlabel/.style={font=\footnotesize,inner sep=2.5pt}
}
\usepackage{booktabs}

\definecolor{datum0}{RGB}{153,203,235}
\definecolor{datum1/2}{RGB}{168,203,170}
\definecolor{datum1}{RGB}{255,199,119}
\definecolor{datum5/4}{RGB}{247,229,117}
\definecolor{datum3/2}{RGB}{113,211,194}
\definecolor{datum2}{RGB}{204,170,219}
\definecolor{datum3}{RGB}{231,175,179}
\definecolor{datum4}{RGB}{191,216,190}
\definecolor{datum5}{RGB}{244,139,94}
\definecolor{datum6}{RGB}{229,214,140}
\definecolor{datum7}{RGB}{214,186,160}
\definecolor{datum8}{RGB}{184,190,226}

\hideLIPIcs
\nolinenumbers

\title{Continuous Reachability in Petri Nets with Ordered Data}
\author{Michael Blondin}{Universit\'e de Sherbrooke, Sherbrooke, Canada}{}{https://orcid.org/0000-0003-2914-2734}{Supported by a Discovery Grant from the Natural Sciences and Engineering Research Council of Canada (NSERC).}
\author{Vanessa Fl\"ugel}{Universit\'e de Sherbrooke, Sherbrooke, Canada \and University of Antwerp, Antwerp, Belgium}{}{https://orcid.org/0009-0005-8028-1248}{}
\author{S{\l}awomir Lasota}{University of Warsaw, Warsaw, Poland}{}{https://orcid.org/0000-0001-8674-4470}{}
\author{Guillermo A. P\'erez}{University of Antwerp, Antwerp, Belgium}{}{https://orcid.org/0000-0002-1200-4952}{Supported by the FWO ``SynthEx'' project (G0AH524N).}
\acknowledgements{Part of this work began at Dagstuhl Seminar~26431,
  \emph{Automated Reasoning in Arithmetic: Logic, Algorithms, Software}.
  Guillermo A. P\'erez thanks OpenAI for API credits provided through its Researcher Access Program.}
\authorrunning{M. Blondin, V. Fl\"ugel, S. Lasota, and G. A. P\'erez}
\Copyright{Michael Blondin, Vanessa Fl\"ugel, S{\l}awomir Lasota, and Guillermo A. P\'erez}
\newcommand{\D}{\mathbb{D}}
\newcommand{\N}{\mathbb{N}}
\newcommand{\Q}{\mathbb{Q}}
\renewcommand{\O}{\mathcal{O}}
\newcommand{\pre}{\operatorname{pre}}
\newcommand{\post}{\operatorname{post}}
\newcommand{\data}{\operatorname{data}}
\DeclareRobustCommand{\datum}[1]{%
  \text{\normalfont\ttfamily
    \providecolor{datum#1}{gray}{0.80}%
    \tikz[baseline=0pt]\node[anchor=base,rectangle,rounded corners=.30em,
      inner sep=0.125em,outer sep=0pt,line width=0pt,
      fill=datum#1,text=black]{#1};}}
\newcommand{\Z}{\mathbb Z}
\newcommand{\supp}[1]{\operatorname{supp}(#1)}
\newcommand{\fire}{\operatorname{fire}}
\newcommand{\erif}{\operatorname{erif}}
\newcommand{\reachp}[1]{\xrightarrow{#1}}
\newcommand{\reach}{\reachp{*}}
\newcommand{\nn}{\mathbb Q_{\geq 0}}
\newcommand{\posimp}[2]{#1>0\Rightarrow #2>0}
\newcommand{\straddle}{\operatorname{strad}}
\newcommand{\cut}{\operatorname{bal}}
\newcommand{\chist}{\mathcal{H}_c}

\begin{document}
\maketitle

\begin{abstract}
We study Petri nets whose tokens carry data from a linearly ordered domain, which transitions can compare. In the continuous semantics, transitions may fire with fractional coefficients, and so continuous reachability over-approximates ordinary reachability. While the latter is undecidable for these nets, the decidability of continuous reachability had remained open. We settle this question by showing that it is decidable, and in fact P-complete over the rationals. Given a net and a finite set $\Gamma$ of data, we construct a convex semi-linear Horn formula defining reachability between markings supported on $\Gamma$. This holds even though reaching the target may require exponentially many data outside $\Gamma$, already when $\Gamma$ has constant size. Density is essential: over the naturals and integers, reachability is P-complete for unary data, but EXPTIME-complete for binary data, even for nets with two variables, which suffice to encode exponentially many iterations of a linear relation.
\end{abstract}

\section{Introduction}\label{sec:intro}

Petri nets are a classical model of concurrency, used, e.g., to analyze
concurrent programs, distributed protocols, business processes and chemical networks.
Their central verification problem, \emph{reachability}, is decidable but
Ackermann-complete~\cite{LerouxS19,CzerwinskiO21,Leroux21}. A standard way around this computational
cost is to relax the firing rule. In the \emph{continuous} semantics, a transition may be fired by a fraction, consuming and
producing that fraction of its usual tokens. Every ordinary run is a continuous
run, so continuous unreachability
certifies ordinary unreachability. Fraca and Haddad showed that continuous reachability is
P-complete~\cite{DBLP:journals/fuin/FracaH15/ContReachability}, and this relaxation has been used in efficient verification tools~\cite{BlondinFHH17,GeffroyLS18,BlondinHO21}.

In many applications of Petri nets, tokens stand for distinguishable entities like processes or messages. Data Petri nets let each token carry a \emph{datum} from an infinite domain, and let transitions compare data, e.g.\ for equality or by a linear order~\cite{DBLP:journals/fuin/LazicNORW08/NetsWithData}. Order comparisons arise naturally. For example, in the colored Petri net of Choppy et al.\ for the election protocol of Nexedi's NEO database, a server gives up its claim to be primary upon learning a larger identifier~\cite[Fig.~6(b)]{ChoppyDEHKP10}. Since identifiers are only compared, an infinite ordered domain abstracts identifier ranges of any size. Without faults, a marking with two primaries must be unreachable~\cite[Sect.~5.2]{ChoppyDEHKP10}. Such safety properties are reachability questions, which the continuous relaxation over-approximates.
Yet, the price of this expressiveness is high. Even with equality tests only, the
decidability of ordinary reachability has long been
open~\cite{DBLP:conf/fossacs/GuptaSAH19/ContReachabilityUDPN}, and a recent preprint
claims that it is undecidable~\cite{Danieli26}.
With ordered data, ordinary reachability is
undecidable~\cite{DBLP:journals/tcs/Rosa-VelardoF11/NuPetriNets}. A
tractable relaxation is therefore all the more valuable.

For unordered data, Gupta et al.\ showed that continuous reachability remains in
polynomial time~\cite{DBLP:conf/fossacs/GuptaSAH19/ContReachabilityUDPN}. If the
given markings use $m$ data and each transition has at most $k$ variables, it suffices to
consider runs using at most $m+k+1$ data, which reduces reachability to linear
inequalities with
implications~\cite{DBLP:conf/fossacs/GuptaSAH19/ContReachabilityUDPN}.
The \emph{state equation}, a necessary condition that sums the effects of all firings, is
solvable in polynomial time both for unordered
data~\cite{DBLP:conf/fossacs/GuptaSAH19/ContReachabilityUDPN} and, as shown by
Hofman and Lasota, for ordered data over the
rationals~\cite{DBLP:conf/concur/HofmanL18/LinEquationsOrdered}. Reachability
itself, however, remains open. Gupta et al.\ proposed continuous reachability for Petri
nets with ordered data as future
work~\cite{DBLP:conf/fossacs/GuptaSAH19/ContReachabilityUDPN}, and Hofman presented it at the Autobóz workshop~\cite{Hofman19/OrderedContinuousReachability}. As observed by Hofman and
R\'o\.zycki, even its decidability over $\Q$ is
unknown~\cite{DBLP:journals/lmcs/HofmanR22/LinEquations}.

Two obstacles separate the state equation from reachability. First, 
the latter may require more data: in \cref{ex:distance} below, a single transition forces runs between markings on three data to use exponentially many intermediate data. Second, the state
equation forgets the order of the firings, so a solution need not ensure each firing
finds its inputs available.

\begin{figure}[tb]
\centering
\begin{tikzpicture}[petrinet]
\node[pnplace,label=left:$p$] (p) at (0,0) {};
\node[pntoken=1] at (p) {$\times 1$};
\node[pntrans,label=below:$t$] (t) at (2.1,0) {};
\node[pnplace,label=right:$c$] (c) at (4.15,0) {};
\draw[pnarc] (p) to[bend left=27] node[pnlabel,above]{$y$} (t);
\draw[pnarc] (t) to[bend left=27] node[pnlabel,below]{$z$} (p);
\draw[pnarc] (t) -- node[pnlabel,above]{$x$} (c);
\node[anchor=west] at (5.5,0) {where $x<y<z$};
\end{tikzpicture}
\caption{Colors represent data, ordered by value. Firing $t(\datum{0},\datum{1},\datum{2})$ with coefficient $1/2$ splits the unit at $p$ equally between data $\datum{1}$ and $\datum{2}$, and adds half a unit of datum $\datum{0}$ at $c$.}
\label{fig:distance}
\end{figure}
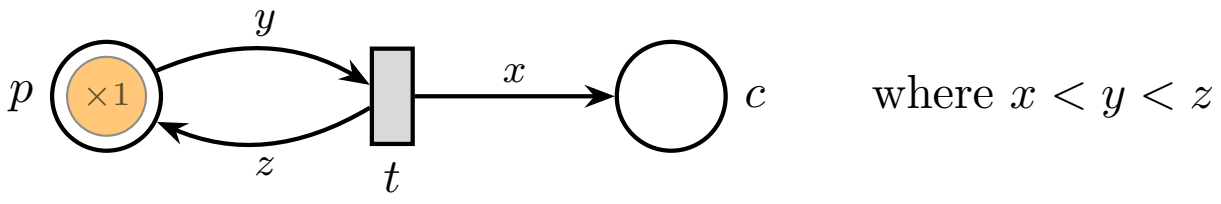

\begin{example}\label{ex:distance}
In \cref{fig:distance}, the circles $p$ and $c$ are \emph{places}. In the initial \emph{marking}, $p$ holds one
token with datum $\datum{1}$, and $c$ is empty. The bar is a \emph{transition} $t$. For an ordinary firing,
choose three data $x<y<z$. As the arrows indicate, $t$ consumes a token with datum $y$
at $p$ and produces one with datum $z$ at $p$ and one with datum $x$ at $c$.

Suppose we want one token with datum $\datum{2}$ at $p$ and two with datum $\datum{0}$ at $c$.
Firing $t(\datum{0},\datum{1},\datum{2})$ gives the right datum at $p$ but only one token at $c$.
Over $\Q$, we can instead fire $t(\datum{0},\datum{1},\datum{3/2})$ and then
$t(\datum{0},\datum{3/2},\datum{2})$. The second firing consumes the token with datum
$\datum{3/2}$ produced by the first, and each adds a token with datum $\datum{0}$ at $c$.

For $n\geq0$, we can likewise reach one token with datum $b>\datum{1}$ at $p$, and $2^n$ with datum $\datum{0}$ at $c$.
Choose $\datum{1}=d_0<\cdots<d_{2^n}=b$ in $\Q$ and fire $t(\datum{0},d_{i-1},d_i)$ for $i \in [1..2^n]$ in order.
Even with fractional firings, every run needs at least $2^n-1$ intermediate data (see \cref{app:distance}).
\end{example}

\subparagraph*{Contributions.}
We show that continuous reachability with ordered data over $\Q$ is decidable, and in fact P-complete. %
More precisely, given a finite set
$\Gamma$ of data, we construct a convex semi-linear Horn formula,
i.e., a conjunction of linear equations and implications $\posimp{x}{y}$, that defines
reachability between markings supported on~$\Gamma$. This
extends the logical characterization of continuous reachability of Blondin and
Haase~\cite{DBLP:conf/lics/BlondinH17/LogicsContReachability} to ordered data,
even though runs between such markings may use exponentially many data outside $\Gamma$.

Over $\N$ and $\Z$, the picture changes. A bounded gap between
two data contains only as many integers as its length, which may be exponential in the
bit length of its endpoints. Continuous reachability and state-equation feasibility are
P-complete for unary data, but EXPTIME-complete for binary data, already for nets with
two variables. For
the lower bound, we show that iterated feasibility of a linear program is EXPTIME-complete, a problem we believe to be of independent interest.
\Cref{tab:bounds} summarizes the complexity landscape.

Density is thus what makes the problem tractable. Over $\Q$, the data of a witness can
always be spread out, and exponentially many of them admit a polynomial description.
Over $\Z$, a bounded gap cannot be widened, and it can encode an exponentially long
computation.

\begin{table}[!ht]
\centering
\caption{Complexity of nonnegative rational state-equation solvability and continuous
reachability. Arc weights, token amounts and rational data use binary encoding. The first two rows are due to Fraca and
Haddad~\cite{DBLP:journals/fuin/FracaH15/ContReachability}, and Gupta et
al.~\cite{DBLP:conf/fossacs/GuptaSAH19/ContReachabilityUDPN}; the others are ours.}
\label{tab:bounds}
\begin{tabular}{lll}
\toprule
\textbf{Data on tokens} & \textbf{State equation} & \textbf{Reachability} \\
\midrule
Ordinary net & P-complete & P-complete\\
Unordered data & P-complete & P-complete\\
Rationals (ordered) & P-complete & P-complete\\
Naturals or integers (ordered, unary) & P-complete & P-complete\\
Naturals or integers (ordered, binary) & EXPTIME-complete & EXPTIME-complete\\
\bottomrule
\end{tabular}
\end{table}

\subparagraph*{Technical overview.}

A run uses only finitely many data, and so is a run of the ordinary net obtained by unfolding the data net on some finite set $E$. On a fixed set, the characterization of Fraca and Haddad applies~\cite{DBLP:conf/lics/BlondinH17/LogicsContReachability}: we need a solution of the state equation whose positive instances can all be fired, in some order and with some coefficients, forward from the initial marking and backward from the final one. The difficulty is that $E$ is not known in advance and, as we have seen, may be exponential. Our proof makes this test succinct in three steps.

First, we represent solutions by the histograms of Hofman and
Lasota~\cite{DBLP:conf/concur/HofmanL18/LinEquationsOrdered} which record, for each
transition, how much it fires with each datum assigned to each variable. We show that
histograms also determine which assignments can occur together, and we evaluate both
firing tests by dynamic programming on a layered graph, which we translate into a convex
semi-linear Horn formula of polynomial size (\cref{sec:histograms,sec:compat}).

Second, a histogram may still have exponentially many columns. Over a dense domain, we may relabel
the data of a run while preserving their order and fixing the data of the initial and target markings,
since there is always room between any two of them. Averaging such relabelings yields a
run whose histogram consists of few blocks of consecutive columns with constant support.
We summarize each block by its row totals and the amounts that cross its two boundaries,
which suffices for the state equation.

Third, the firing tests may still distinguish the columns of a block. We use three
types per block, one for each end and one for the interior. We then compute availability
on all three types and show that testing the two ends suffices. Encoding these tests
yields the polynomial-size formula (this and the previous step are developed in \cref{sec:block-compression}).

For the lower bound over the integers, we exploit the fact that a bounded gap
cannot be widened. A net with two variables can force moves to the next integer
and check one iteration of a linear relation at each step. With binary data,
the number of iterations can be exponential (\cref{sec:discrete}).

\subparagraph*{Related work.}
\emph{Continuous nets.} Continuous Petri nets were introduced by David and
Alla~\cite{DavidAlla87}. Their reachability problem was studied by Recalde, J\'ulvez and
Silva~\cite{JRS03} and shown to be in polynomial time by Fraca and
Haddad~\cite{DBLP:journals/fuin/FracaH15/ContReachability}. Blondin and Haase
characterized it in existential linear arithmetic, as well as for vector addition systems with
states~\cite{DBLP:conf/lics/BlondinH17/LogicsContReachability}. Continuous reachability
underlies practical algorithms for coverability and reachability, e.g.\ it was used as a distance heuristic to guide the search for
runs~\cite{BlondinHO21}. It is one of several relaxations of Petri nets, alongside the
state equation and integer relaxations, where places may hold negative
amounts~\cite{ChistikovHH18}; these are combined with traps and siphons in the
verification of concurrent programs and population
protocols~\cite{EsparzaLMMN14,BlondinEJM17}.

\emph{Continuous semantics for richer models.} Continuous semantics have also recently been
studied for models whose ordinary reachability problem is open or undecidable.
Reachability in continuous pushdown VASS is NEXPTIME-complete~\cite{BalasubramanianMTZ24},
and decidable in polynomial time in dimension one~\cite{PerezR24}. Balasubramanian et
al.\ obtained general decidability results for systems with continuous
counters~\cite{BalasubramanianHMTZ26}.

\emph{Nets with data.}
Data nets were introduced by Lazi\'c et al.~\cite{DBLP:journals/fuin/LazicNORW08/NetsWithData}, who proved coverability decidable for all data nets.
Data nets without whole-place operations can be viewed as colored Petri
nets~\cite{Jensen81} with an infinite set of colors. Transitions can only test
colors for equality and, in the ordered case, compare them according to their order.
For unordered data, coverability takes hyper-Ackermannian time~\cite{HofmanLLLST16}
and reachability remains open~\cite{DBLP:conf/fossacs/GuptaSAH19/ContReachabilityUDPN}
(see however~\cite{Danieli26}). Reachability is undecidable with fresh data creation and thus also for ordered data,
where comparisons can enforce freshness~\cite{DBLP:journals/tcs/Rosa-VelardoF11/NuPetriNets}. Lasota studied the border of decidability for nets with data over general
domains~\cite{Lasota16}. Closely related are timed-arc Petri nets, whose tokens carry real-valued ages that elapse together and are compared with constants~\cite{AbdullaN01}.

\emph{Linear equations with data.} The state equation of nets with data leads to linear
equations over data vectors, studied for unordered data by Hofman, Leroux and
Totzke~\cite{HofmanLT17} and by Hofman and
R\'o\.zycki~\cite{DBLP:journals/lmcs/HofmanR22/LinEquations}, and for ordered data by
Hofman and Lasota~\cite{DBLP:conf/concur/HofmanL18/LinEquationsOrdered}. These are
instances of orbit-finite systems of linear equations in sets with
atoms~\cite{GhoshHL22}.

\section{Ordered data Petri nets}\label{sec:model}

An ordered data Petri net $\mathcal N$ has a finite set $P$ of \emph{places}, where tokens are
held, and a finite set $T$ of \emph{transitions} (disjoint from $P$), which consume and produce tokens. Each token
carries a \emph{datum}, also called its \emph{color}. The data come from a domain
$\D\in\{\Q,\N,\Z\}$ with its numerical order, where $\N$ starts at zero. Thus, the yellow-orange
$\datum{1}$ is smaller than the purple $\datum{2}$.

A \emph{marking} $M \colon P\times \D\to\nn$ gives the amount of each color at each place.
Thus, $M(p,a)=1/2$ means that $p$ holds half
a unit of color $a$. Write $p_a$ for one unit of color $a$ at $p$. %
So, $\tfrac12 p_{\datum{1}}+\tfrac12 p_{\datum{2}}$ gives one unit at $p$, half of each
color. Equivalently, we may view $M$ as a family of data-free markings
$M(\cdot,a)$, one per datum $a$. We restrict our attention to markings with finitely many nonzero entries and add, scale and compare them coordinatewise. 

The \emph{support} of a nonnegative function $f$ is $\supp{f}=\{i:f(i)>0\}$.
Thus, $\supp{M}$ consists of pairs $(p,a)$, and
$\data(M)=\{a:(p,a)\in\supp{M}\text{ for some }p\in P\}$.

\subparagraph*{Transitions.}
For complexity matters, we suppose an ordered data Petri net is given as explicit lists $P$, $T$, and a shared variable set $X=\{x_1,\ldots,x_k\}$,
ordered by $x_1<\cdots<x_k$, with $k\geq1$. Each $t\in T$ has binary-encoded input and output arc weights
$\pre_t,\post_t \colon P\times X\to\N$. The input places for $x_i$ are those $p$ with
$\pre_t(p,x_i)>0$, and its output places have $\post_t(p,x_i)>0$.

Each \emph{firing} of $t$ assigns $x_i$ the datum $a_i$, where
$\boldsymbol a=(a_1,\ldots,a_k)\in \D^k$ and $a_1<\cdots<a_k$.
This gives the \emph{instance} $\tau=t(\boldsymbol a)$.
For example, with $x<y<z$, choosing $\datum{1}$ for $x$ and $\datum{2}$ for $z$ leaves no integer for
$y$, so unless $\D$ is $\mathbb{Q}$, no instance of $t$ can realize that assignment.

In a transition instance, the input $p_{x_i}$ becomes $p_{a_i}$ when $x_i$ is
assigned $a_i$. For example, the arcs in \cref{fig:distance} give input $p_y$ and output
$p_z+c_x$. The instance $t(\datum{0},\datum{1},\datum{2})$ therefore consumes
$p_{\datum{1}}$ and produces $p_{\datum{2}}+c_{\datum{0}}$ at coefficient one.
In general, $\pre_\tau(p,a_i)=\pre_t(p,x_i)$ and $\post_\tau(p,a_i)=\post_t(p,x_i)$,
with both weights zero at unassigned data.

\subparagraph*{Firing a fraction of a transition.}
We use the rational firing semantics of Blondin et al.~\cite[Sect.~2.3]{BFHH17}. An instance $\tau$ with \emph{firing
coefficient} $\alpha\in\Q\cap(0,1]$ is enabled at $M$ if $M\geq\alpha\pre_\tau$. Firing it gives
$M'=M-\alpha\pre_\tau+\alpha\post_\tau$. A finite sequence of enabled firings is a \emph{run}.
We write $M\reach M'$ if a run takes $M$ to $M'$. Allowing any positive rational
coefficient gives the same relation, since an enabled step of size $\alpha$ can be split
into $\lceil\alpha\rceil$ equal steps.

The effect of a run $\rho$ depends only on how much each instance fires.
For each $\tau$, let $\Phi_\rho(\tau)$ be the sum of its firing coefficients in
$\rho$. We call $\Phi_\rho$ the \emph{rational Parikh image} of $\rho$.
The \emph{state equation} for $M,M'$ asks
for a finitely supported function $\Phi$ from instances to $\nn$ satisfying
\begin{equation}\label{eq:state}
       M'-M=\sum_\tau \Phi(\tau)(\post_\tau-\pre_\tau).
\end{equation}
Every run $\rho$ from $M$ to $M'$ yields a solution $\Phi_\rho$. An arbitrary solution, however, may not correspond to a run from $M$ to $M'$. For example, consider a net with one transition that consumes two units of one color at $p$ and returns one
there. Giving the instance $2p_{\datum{0}}\mapsto p_{\datum{0}}$ coefficient one, and all others zero,
solves the equation for $M = p_{\datum{0}}$ and $M'$ being zero. However, observe that firing from any $m p_{\datum{0}}$, with $m>0$, using any coefficient $\alpha \in (0,1]$ returns at least $\alpha m/2 > 0$ to $p$. Since runs are finite sequences, we never actually empty $p$.

\subparagraph*{Restricting the data.}
Although $\D$ is infinite, each run uses only finitely many data. Fix a finite set
$\Gamma\subseteq \D$ containing $\data(M)\cup\data(M')$.
We call the elements of $\Gamma$ \emph{fixed data values}. A \emph{gap} of $\Gamma$ is an open interval between consecutive fixed data values, or a tail
before the first or after the last one. 
A finite set $E$ with $\Gamma\subseteq E\subseteq \D$ induces an ordinary net
$\mathcal N_E$ --- whose tokens carry no data --- with places $P\times E$ and
transitions $I_E$, consisting of all instances that assign to each variable a value in $E$.
Intuitively, fixing a finite set $E$ of colors allows us to keep that many copies of each place and to have each instance become a separate transition.
Within $\mathcal N_E$, we identify
each marking $M$ with its restriction $M|_E$ to $P\times E$ when interpreted as a marking in $\mathcal N$. The following is immediate from this discussion.
\begin{lemma}\label{lem:finite-restriction}
$M\reach M'$ if and only if $M|_E\reach M'|_E$ in $\mathcal N_E$ for some finite
$\Gamma\subseteq E\subseteq \D$.
\end{lemma}

Checking whether there is a run from $M$ to $M'$ thus reduces to finding a suitable $E=\{d_1<\cdots<d_m\} \supseteq \Gamma$ and a run $\rho$ in the net $\mathcal{N}_E$. The rational Parikh image of $\rho$ must satisfy the state equation. Note that $\mathcal N_E$ has $|P|m$ places and
$|T|\binom{m}{k}$ transitions. Writing or checking its state equation naively may thus
take exponential resources. Fortunately, there is a  representation of rational Parikh images of runs, called \emph{histograms} \cite{HofmanLT17,DBLP:conf/concur/HofmanL18/LinEquationsOrdered}, that helps us streamline checking satisfiability of the state equation. Later, we show that histograms are further convenient for checking the existence of a run from $M$ to $M'$.

\section{Histograms and the state equation}\label{sec:histograms}
Throughout this section and the next one, we fix a finite set
$E=\{d_1<\cdots<d_m\}\supseteq\Gamma$. All results depend only on the order
of the elements of $E$, and apply to all three data domains.

We start from the following observation: In $\mathcal{N}$, to determine the effect
of $t$ at $(p,d_j)$, it suffices to know how much $t$ fires with $x_i=d_j$
for each $i$.
Given $\Phi\colon I_E\to\nn$, let $H_t$ be the $k\times m$ matrix of these
amounts (with a row even for variables with zero arc weights.) Writing the
markings as matrices with columns $M(\cdot,d_j)$ and $M'(\cdot,d_j)$,
\cref{eq:state} becomes
\begin{equation}\label{eq:histogram-state}
 M'|_E-M|_E=\sum_{t\in T}(\post_t-\pre_t)H_t,\qquad
 \text{where } H_t(i,j)=\sum_{\boldsymbol a:\,a_i=d_j}\Phi(t(\boldsymbol a)).
\end{equation}

It is convenient to work directly with the matrices $H_t$ when solving the state
equation. To this end, we first characterize which families of matrices arise
from a coefficient function $\Phi$ as in \cref{eq:histogram-state}. Each instance of $t$
contributes the same coefficient to every row of $H_t$. Whenever it assigns a datum at most $d_j$ to $x_{i+1}$, it also assigns a
datum strictly below $d_j$ to $x_i$. Thus, the row totals agree and
\begin{equation}\label{eq:prefix}
   \straddle_j(t,i):=\sum_{\ell<j}H_t(i,\ell)-\sum_{\ell\leq j}H_t(i+1,\ell)\ \geq 0
   \qquad (1\leq i<k,\ 1\leq j\leq m).
\end{equation}
We call $\straddle_j(t,i)$ the \emph{straddling value} at $d_j$ for this row pair.
For any $\Phi$ inducing $H_t$, the second sum cancels the terms of the first
with $a_{i+1}\le d_j$. Thus
\begin{equation}\label{eq:straddling-decomposition}
 \straddle_j(t,i)=\sum_{\boldsymbol a:\,a_i<d_j<a_{i+1}}\Phi(t(\boldsymbol a)).
\end{equation}
The straddling values are therefore independent of the choice of coefficients inducing $H_t$.
A nonnegative rational matrix with equal row totals satisfying \cref{eq:prefix} is a
\emph{histogram}. 

Hofman and Lasota introduced these matrices for ordered data, building
on the unordered histograms of Hofman, Leroux and Totzke~\cite{HofmanLT17}.
We call a coefficient function $\Phi$ inducing $H=(H_t)_{t\in T}$ a
\emph{decomposition} of $H$. 

\begin{lemma}[{\cite[Lem.~6]{DBLP:conf/concur/HofmanL18/LinEquationsOrdered}}]\label{lem:decomposition}
A family $H=(H_t)_{t\in T}$ of nonnegative rational $k\times m$ matrices
has a decomposition if and only if every $H_t$ is a histogram.
\end{lemma}

\subparagraph*{Checking the state equation column by column.}
Stack the matrices $H_t$ vertically, labeling the row for variable $x_i$ of
transition $t$ by $(t,x_i)$. In formulas, we sometimes write $(t,i)$ instead of $(t,x_i)$ for a row. Let $\boldsymbol h_j$ denote the column at $d_j$, so that $ h_j(t,i) = H_t(i,j)$, and for each $p\in P$ and row $(t,i)$, put $\Delta(p,(t,i))=\post_t(p,x_i)-\pre_t(p,x_i)$. Then, the left-hand side equality in \cref{eq:histogram-state} is equivalent to the following family of equations:
\begin{equation}\label{eqn:marking-change}
\Delta \boldsymbol h_j = M'(\cdot,d_j) - M(\cdot, d_j) \qquad (1 \leq j \leq m).
\end{equation}

\begin{example}\label{ex:stacked-histograms}
Take $t(x,y)\colon p_x\mapsto q_y$ and $u(x,y)\colon q_x\mapsto r_y$ with $x<y$.
Giving $t(\datum{0},\datum{1})$ and $u(\datum{1},\datum{2})$ coefficient $1/2$ each
yields the following stacked histograms.
\begin{center}
\small
$\begin{array}{c|ccc}
 d_j&\datum{0}&\datum{1}&\datum{2}\\\hline
 (t,x)&1/2&0&0\\
 (t,y)&0&1/2&0\\\hline
 (u,x)&0&1/2&0\\
 (u,y)&0&0&1/2
\end{array}$
\end{center}
In the middle column, $t$ produces half a unit at $(q,\datum{1})$ and $u$
consumes it. Since $\datum{1}$ is the second datum, we thus have that $\Delta \boldsymbol h_2 = \boldsymbol 0$.
\end{example}

Imagine now reading the columns from left to right to check whether some solution of the state equation induces the given matrices $(H_t)_{t \in T}$. We have just seen that we can check the state equation one column at a time.
What additional information must we retain from the preceding columns to also check that the straddling values are nonnegative and the row totals agree within each $H_t$?

For a column $\boldsymbol h\colon T\times[1..k]\to\nn$, define
$\boldsymbol h^-,\boldsymbol h^+\colon T\times[1..k)\to\nn$
by $h^-(t,i)=h(t,i+1)$ and $h^+(t,i)=h(t,i)$.
Following Hofman and Lasota~\cite[Lem.~14]{DBLP:conf/concur/HofmanL18/LinEquationsOrdered},
let $\boldsymbol \cut_1=\boldsymbol 0$ and
\begin{equation}\label{eq:scan}
 \boldsymbol \straddle_j=\boldsymbol \cut_j-\boldsymbol h_j^-,\qquad
 \boldsymbol \cut_{j+1}=\boldsymbol \straddle_j+\boldsymbol h_j^+
 \qquad(1\leq j\leq m).
\end{equation}
We call $\cut_j(t,i)$ the \emph{cut balance} for rows $i$ and $i+1$ of $H_t$
after the first $j-1$ columns.

\begin{lemma}\label{lem:histogram-columns}
Nonnegative rational columns $(\boldsymbol h_j)_{j=1}^m$ are induced by a solution of the state equation
on $E$ if and only if $\boldsymbol \cut_{m+1}=\boldsymbol 0$, each column satisfies $\boldsymbol \straddle_j\geq\boldsymbol 0$ and
$\Delta\boldsymbol h_j=M'(\cdot,d_j)-M(\cdot,d_j)$.
\end{lemma}
\begin{proof}
By induction on $j$, \cref{eq:scan} gives
\(
 \cut_j(t,i)=\sum_{\ell<j}\left(H_t(i,\ell)-H_t(i+1,\ell)\right)\)
for all \(1\leq j\leq m+1\).
For $1\leq j\leq m$, subtracting $H_t(i+1,j)$ from $\cut_j(t,i)$ yields
precisely the straddling value $\straddle_j(t,i)$ from \cref{eq:prefix}.
For $j=m+1$, the sum is the difference between the totals of rows $i$ and $i+1$.
Thus $\boldsymbol \cut_{m+1}=\boldsymbol 0$ if and only if the row totals agree
within each $H_t$.

It follows that the first condition in every column together with
$\boldsymbol \cut_{m+1}=\boldsymbol 0$ is equivalent to all $H_t$ being histograms.
By \cref{lem:decomposition}, this is equivalent to the existence of a decomposition
$\Phi$. By \cref{eqn:marking-change}, such a decomposition satisfies the state
equation if and only if the second condition holds in every column.
\end{proof}

In particular, for any decomposition $\Phi$ and $1\leq j\leq m$, the cut balance
$\cut_j(t,i)$ is the total coefficient of instances of $t$ with $a_i<d_j\leq a_{i+1}$.
\Cref{app:scan} illustrates the scan on \cref{ex:stacked-histograms}.

\begin{example}\label{ex:scan}
Recall the net of \cref{fig:distance}, whose only transition is
$t(x,y,z)\colon p_y\mapsto p_z+c_x$, with $x<y<z$. Over $\Q$, consider the run
from $p_{\datum{1}}$ to $p_{\datum{2}}+2c_{\datum{0}}$ that fires
\(
 t(\datum{0},\datum{1},\datum{3/2})
 \) and \( t(\datum{0},\datum{3/2},\datum{2})
\)
in this order, each with coefficient one. Its histogram is
\begin{center}
\small
$\begin{array}{c|cccc}
 d_j&\datum{0}&\datum{1}&\datum{3/2}&\datum{2}\\ \hline
 (t,x)&2&0&0&0\\
 (t,y)&0&1&1&0\\
 (t,z)&0&0&1&1
\end{array}$
\end{center}
At $\datum{3/2}$ the first firing produces one unit at $p$ and the second consumes it, so
the column has zero effect. For the variable pairs $(x,y),(y,z)$, subtracting $\boldsymbol h_3^-=(1,1)$
from $\boldsymbol \cut_3=(1,1)$ gives $\boldsymbol \straddle_3=(0,0)$. Indeed, neither firing satisfies
$x<\datum{3/2}<y$ or $y<\datum{3/2}<z$. Adding $\boldsymbol h_3^+=(0,1)$ gives $\boldsymbol \cut_4=(0,1)$.
At a zero column inserted at $\datum{5/4}$, the straddling values would be $(1,1)$. The second firing would straddle it with $(x,y)$, and the first with $(y,z)$.
\end{example}

Later in the paper, we will need to know which rows have a positive entry at $d_j$
and which pairs of consecutive variables can straddle it. We record these in the
set of \emph{active rows} $A_j=\supp{\boldsymbol h_j}$ and the \emph{straddling support}
$S_j=\supp{\boldsymbol \straddle_j}$, respectively.

\section{From histograms to runs}\label{sec:compat}

Recall that the rational Parikh image of every run from $M$ to $M'$ is a solution
of the state equation. The converse, however, need not hold. The state equation
accounts for the overall effect of the firings but does not require that the tokens
consumed by each firing be available when it takes place.
In this section, we characterize which histograms are induced by runs
from $M$ to $M'$. A first difficulty is that histograms record the assignments to
each variable separately, whereas firing a transition requires all its inputs to
be available simultaneously. We begin by determining which assignments
can occur together in an instance of a decomposition.

\newcommand{\compat}[1]{\mathrm{compat}(#1)}

\subsection{Compatible instances}\label{sec:compatible-instances}

Recall that $E=\{d_1<\cdots<d_m\}$ and fix a family of histograms $H=(H_t)_{t\in T}$ on $E$.
An instance $\tau\in I_E$ is \emph{compatible} with $H$ if some decomposition $\Phi$ of $H$
satisfies $\Phi(\tau)>0$. Write $\compat{H}$ for the set of instances compatible with $H$.
A compatible instance $t(\boldsymbol a)$ selects one positive entry in each row of $H_t$.
Note that even an increasing choice of positive entries (visually, a diagonal in the histogram) may fail to give a compatible instance.

\newcommand{\compatHistogram}[2][plain]{%
  \begingroup\small
  \begin{tikzpicture}[
    plain/.style={x=7.2mm,y=-\baselineskip,row positions={-.4/0/4/5/5.5}},
    graph/.style={x=7.5mm,y=-6.9mm,row positions={-.15/.11/3.92/4.58/4.91}},
    row positions/.code args={##1/##2/##3/##4/##5}{%
      \def\topY{##1}\def\headerY{##2}\def\firstZ{##3}\def\secondZ{##4}\def\bottomY{##5}},
    #1]
    \node[anchor=east,inner xsep=.55em] (labels) at (.5,\firstZ) {$\straddle_j(t,x)$};
    \node at (labels.center |- 0,\secondZ) {$\straddle_j(t,y)$};
    \draw[thin] (labels.west |- 0,.46)--(5.5,.46)
      (labels.west |- 0,3.54)--(5.5,3.54) (.5,\topY)--(.5,\bottomY);
    \node at (labels.center |- 0,\headerY) {$d_j$};
    \foreach \j in {1,...,5}
      \node[rounded corners=.3em,inner sep=.15em,fill=datum\j,font=\ttfamily]
        at (\j,\headerY) {\j};
    \foreach \i/\var in {1/x,2/y,3/z}
      \node at (labels.center |- 0,\i) {$(t,\var)$};
    \foreach \i/\j in {1/3,1/4,1/5,2/1,2/4,2/5,3/1,3/2,3/3}
      \node[black!62] at (\j,\i) {$0$};
    #2
    \foreach \j in {1,...,5} \node at (\j,\firstZ) {$0$};
    \foreach \j/\v in {1/0,2/0,3/1,4/1,5/0} \node at (\j,\secondZ) {$\v$};
  \end{tikzpicture}%
  \endgroup
}

\begin{example}\label{ex:compat}
Let $t(x,y,z)\colon p_x+q_y\mapsto r_z$ with $x<y<z$. Give coefficient one to each of
the instances $t(\datum{1},\datum{2},\datum{4})$ and $t(\datum{2},\datum{3},\datum{5})$.
Their histogram and straddling values are shown below.
\begin{center}
\compatHistogram{
  \foreach \i/\j in {1/1,2/3,3/4} \node at (\j,\i) {$\boldsymbol{1}$};
  \foreach \i/\j in {1/2,2/2,3/5} \node at (\j,\i) {$1$};
}
\end{center}
The bold entries suggest the instance $t(\datum{1},\datum{3},\datum{4})$.
However, the straddling value $\straddle_2(t,x)$ at datum $\datum{2}$, which concerns
the variable pair $(x,y)$, is zero. Thus, no instance in any decomposition
can assign $x<\datum{2}<y$, ruling out $t(\datum{1},\datum{3},\datum{4})$.

In contrast, the straddling values $\straddle_3(t,y)$ and $\straddle_4(t,y)$, which concern
the variable pair $(y,z)$, are both positive. Indeed, swapping the two
$z$-assignments gives $t(\datum{1},\datum{2},\datum{5})$ and
$t(\datum{2},\datum{3},\datum{4})$ with the same histogram. Thus, all four
instances are compatible.
\end{example}

We now characterize the instances compatible with $H$. Moreover, we show that
although compatibility is defined separately for each instance, there exists a
single decomposition of $H$ whose support is exactly $\compat{H}$.\footnote{In the
terminology of Hofman and Lasota~\cite[Sects.~4 and~6.1]{DBLP:conf/concur/HofmanL18/LinEquationsOrdered},
compatibility asks whether a given simple histogram, up to positive scaling, occurs as a
summand in some decomposition of $H_t$.}

\begin{lemma}\label{lem:histogram-compatibility}
Let $H$ be a family of histograms on $E$ and fix an instance $t(\boldsymbol a)\in I_E$. For each $i$, let $j_i$ be the column index such that $a_i=d_{j_i}$. Then $t(\boldsymbol a) \in \compat{H}$ if and only if:
\begin{itemize}
\item For each $i$, $H_t(i,j_i)>0$, and
\item For each $i<k$, the straddling value $\straddle_j(t,i)$ is positive whenever $a_i<d_j<a_{i+1}$.
\end{itemize}
Moreover, $H$ has a decomposition with support exactly $\compat{H}$.
\end{lemma}
\begin{proof}
Suppose that some decomposition $\Phi$ of $H$ assigns a positive coefficient to
$t(\boldsymbol a)$. Since $a_i=d_{j_i}$, \cref{eq:histogram-state} gives
\( H_t(i,j_i)\geq\Phi(t(\boldsymbol a))>0 \)
for all $i \in [1..k]$.
Moreover, by \cref{eq:straddling-decomposition}, we know that
\( \straddle_j(t,i)\geq\Phi(t(\boldsymbol a))>0\)
whenever \(a_i<d_j<a_{i+1}.
\)
So, both conditions are necessary.

Conversely, suppose both conditions hold. Choose a positive rational $\varepsilon$
strictly smaller than all of the histogram entries and straddling values required to be positive
by the two conditions. Subtract $\varepsilon$ from $H_t(i,j_i)$ for every $i$.
Every row total of $H_t$ decreases by $\varepsilon$. By \cref{eq:prefix}, the first sum defining \(\straddle_j(t,i)\) decreases by \(\varepsilon\) exactly when \(a_i<d_j\), and the second exactly when \(a_{i+1}\leq d_j\). Hence \(\straddle_j(t,i)\) decreases by \(\varepsilon\) whenever \(a_i<d_j<a_{i+1}\) and remains unchanged otherwise. This means the resulting matrix is still a histogram, and by \cref{lem:decomposition}, we get that it has a decomposition. Then, we modify it by adding $\varepsilon$ to the coefficient
of $t(\boldsymbol a)$. This yields a decomposition of the original family $H$ in which $t(\boldsymbol a)$ has positive coefficient. Hence $t(\boldsymbol a)$ is compatible with $H$.

For the final assertion, observe that our choice of $\varepsilon$ preserves the
positivity of all histogram entries and straddling values that were positive
before the subtraction. Thus, by the characterization just proved, the set of
compatible instances remains unchanged. We may therefore repeat the subtraction
for every instance in $\compat{H}$, choosing $\varepsilon$ anew at each step.
Decomposing the remaining family by \cref{lem:decomposition} and adding back the
subtracted coefficients yields a decomposition of $H$ whose support is exactly
$\compat{H}$.
\end{proof}

\begin{example}\label{ex:common-support}
Consider again the histogram $H_t$ of \cref{ex:compat}. We apply the
construction of the proof of \cref{lem:histogram-compatibility}.

First, consider $t(\datum{1},\datum{2},\datum{4})$. The three corresponding
entries and the straddling value $\straddle_3(t,y)$ are all equal to one. We may
therefore choose $\varepsilon=1/3$. After the subtraction, these four values
become $2/3$.
Next, consider $t(\datum{2},\datum{3},\datum{5})$. Its three corresponding
entries and the straddling value $\straddle_4(t,y)$ are still equal to one, so we may
again choose $\varepsilon=1/3$. The resulting histogram is $\tfrac23 H_t$.

We proceed similarly with $t(\datum{1},\datum{2},\datum{5})$ and then
$t(\datum{2},\datum{3},\datum{4})$, choosing $\varepsilon=1/3$ at each step.
This leaves $\tfrac13 H_t$, which we decompose by assigning coefficient $1/3$
to each of the two original instances.
Adding back the subtracted coefficients yields the following decomposition of $H$:
\[
\Phi(t(\datum{1},\datum{2},\datum{4}))=\Phi(t(\datum{2},\datum{3},\datum{5}))=\tfrac23, \qquad
\Phi(t(\datum{1},\datum{2},\datum{5}))=\Phi(t(\datum{2},\datum{3},\datum{4}))=\tfrac13.
\]
Its support is exactly $\compat{H}$.
\end{example}

Equipped with our characterization of compatible instances, we now turn to
reachability. We first recall a result for ordinary Petri nets. It characterizes the
rational Parikh images of runs from $M$ to $M'$ by combining the state equation
with conditions on their supports. We will then reformulate this characterization
in terms of histograms and compatible instances.

\subsection{Testing firing sets on a finite data set}\label{sec:finite-firing}

A set $U\subseteq I_E$ is a \emph{firing set} from $M$ if there is a run
of $\mathcal N_E$ from $M$ to some marking $M''$ that uses exactly the instances
in $U$~\cite[Def.~6]{JRS03}. In particular, we do not require $M''=M'$.

The result below also makes use of the \emph{reverse net}. The reverse
net of $\mathcal N$ is obtained by exchanging $\pre_t$ and $\post_t$ for every
transition $t\in T$, leaving the order of the variables unchanged. Intuitively,
firing an instance in the reverse net undoes its firing in the original net.
The rational-coefficient  characterization that we use is due to Blondin and Haase~\cite{DBLP:conf/lics/BlondinH17/LogicsContReachability}.

\begin{theorem}[Fraca--Haddad~{\cite[Prop.~3.4]{DBLP:conf/lics/BlondinH17/LogicsContReachability}}]\label{thm:fh}
Fix $\Phi\colon I_E\to\nn$. There is a run of $\mathcal N_E$ from $M$ to $M'$ with rational
Parikh image $\Phi$ if and only if $\Phi$ satisfies \cref{eq:state} and its support is a
firing set both from $M$ and, in the reverse net, from $M'$.
\end{theorem}

\subparagraph*{Closure under firings.}
To test a proposed firing set $U\subseteq I_E$, Fraca and Haddad keep track of the place-datum pairs
that can acquire tokens using instances in $U$~\cite[Algo.~1]{DBLP:journals/fuin/FracaH15/ContReachability}.
The \emph{input} and \emph{output pairs} of an instance $\tau$ are the elements of
$\supp{\pre_\tau}$ and $\supp{\post_\tau}$, respectively.
For a set of instances $U$, we take the respective unions over $\tau\in U$.
Write $\fire_U^r(M)$ for pairs \emph{available} after $r$ rounds.
Initially, $\fire_U^0(M)=\supp{M}$. To obtain $\fire_U^{r+1}(M)$, add to
$\fire_U^r(M)$ the output pairs of every $\tau\in U$ whose input pairs
all belong to $\fire_U^r(M)$. Then,  $\fire_U^*(M)=\bigcup_{r\ge 0}\fire_U^r(M)$
is the least set containing $\supp{M}$ and closed under this rule.
We write $\erif_U^*(M')$ for the closure obtained from $M'$ in the reverse net.

\begin{lemma}[{\cite[Cor.~19]{DBLP:journals/fuin/FracaH15/ContReachability}}]\label{lem:firing-closure}
A set $U$ is a firing set from $M$ if and only if $\fire_U^*(M)$ contains all input pairs of $U$.
\end{lemma}

Our intention is to use the above result to check whether a histogram family $H$ satisfies the Fraca--Haddad support conditions. By \cref{lem:histogram-compatibility}, $H$ admits
a decomposition with support $U=\compat{H}$. Applying the closure rule
to one instance at a time may require enumerating exponentially many
instances. Instead, we compute $\fire_U^*(M)$ by dynamic programming directly
on the histograms.

\subparagraph*{Computing the closure from histograms.}
At the start of round $r+1$, let $C=\fire_U^r(M)$. We need the outputs of
all compatible instances whose inputs belong to $C$. For each transition
$t$, we build a graph with one layer per variable. Its \emph{full paths}, i.e.\ those from the first
to the last layer, represent precisely the compatible instances whose inputs are all in $C$.

In layer $i$, a vertex $(i,j)$ represents the assignment $x_i=d_j$.
By the first condition of \cref{lem:histogram-compatibility}, the
row $(t,i)$ must be active at $d_j$. Moreover, every input
place for $x_i$ must have color $d_j$ available in $C$. Thus, we keep
$(i,j)$ if
\begin{equation}\label{eq:finite-vertex}
 (t,i)\in A_j\qquad\text{and}\qquad
 \{(p,d_j) \mid p \in P,\, \pre_t(p,x_i) > 0\} \subseteq C.
\end{equation}
To connect two consecutive layers, we require that the assignments
respect the variable order and that the straddling values at all
intervening data be positive, as required by the second condition of
\cref{lem:histogram-compatibility}. Thus, we draw an edge
$(i,j)\to(i+1,\ell)$ between retained vertices if
\begin{equation}\label{eq:finite-intervening}
 j<\ell \qquad\text{and}\qquad (t,i)\in S_s\quad\text{for all } j<s<\ell.
\end{equation}
Every edge advances one layer. Hence, we get a directed acyclic graph.

\tikzset{
  graph size/.style={},
  compact firing graph/.style={x=5.5mm,y=-6.1mm,baseline=(current bounding box.center),
    graph size/.style={
      vertex/.append style={minimum size=3.95mm,outer sep=.3pt,line width=.75pt,
        dash pattern=on 0pt off 1.65pt},
      arc/.append style={line width=.85pt,dash pattern=on 0pt off 1.85pt,
        -{Stealth[length=1.5mm,width=1.2mm]},shorten <=.5pt,shorten >=.45pt}}}
}
\newcommand{\firingGraph}[1][]{%
\compatHistogram[graph,#1]{
  \definecolor{graphblue}{RGB}{13,77,132}
  \tikzset{
    vertex/.style={draw=graphblue,circle,minimum size=4.8mm,outer sep=.45pt,
      inner sep=0pt,line width=.9pt,line cap=round,dash pattern=on 0pt off 1.9pt},
    arc/.style={draw=graphblue,line width=1.05pt,line cap=round,
      dash pattern=on 0pt off 2.25pt,-{Stealth[length=2.1mm,width=1.7mm]},
      shorten <=1pt,shorten >=.6pt}
  }
  \tikzset{graph size}
  \foreach \i/\j in {1/1,1/2,2/3,3/4,3/5}
    \node[vertex] (n\i\j) at (\j,\i) {$1$};
  \node at (2,2) {$1$};
  \draw[arc] (n12) -- (n23);
  \draw[arc] (n23) -- (n34);
  \draw[arc] (n23) to[out=-13,in=140] (n35);
}%
}

\begin{example}\label{ex:finite-firing-graph}
Let $H$ be the histogram of \cref{ex:compat} and $U=\compat{H}$. We construct
the graph for the first round with
$C=\fire_U^0(M)=\{(p,\datum{1}),(p,\datum{2}),(q,\datum{3})\}$.
The support nets show the colors available before the round (left) and
after it (right), each marked $>0$. We circle a positive entry $H_t(i,j)$
if every input place for $x_i$ has color $d_j$ in the net on the left.
\par\smallskip
\begingroup
\newcommand{\supportNet}[1]{%
\begin{tikzpicture}[petrinet,x=1mm,y=1mm,font=\small,
  place/.style={pnplace,minimum size=11.8mm},
  token/.style={pntoken=##1,minimum size=4.95mm,font=\scriptsize}]
  \node[place,label=above:$p$] (p) at (0,8.5) {};
  \node[place,label=below:$q$] (q) at (0,-8.5) {};
  \node[pntrans,label=below:$t$] (t) at (12.6,0) {};
  \node[place,label=above:$r$] (r) at (25,0) {};
  \draw[pnarc] (p) -- node[pnlabel,above right=.1mm] {$x$} (t);
  \draw[pnarc] (q) -- node[pnlabel,below right=.1mm] {$y$} (t);
  \draw[pnarc] (t) -- node[pnlabel,above=1mm] {$z$} (r);
  \node[token=1] at ([xshift=-2.65mm]p) {${>}0$};
  \node[token=2] at ([xshift=2.65mm]p) {${>}0$};
  \node[token=3] at (q) {${>}0$};
  \ifnum#1=1
    \node[token=4] at ([xshift=-2.65mm]r) {${>}0$};
    \node[token=5] at ([xshift=2.65mm]r) {${>}0$};
  \fi
\end{tikzpicture}%
}

\setlength{\tabcolsep}{0pt}
\noindent\begin{tabular*}{\linewidth}{@{\extracolsep{\fill}}ccc@{}}
$\vcenter{\hbox{\supportNet{0}}}$ & $\vcenter{\hbox{\firingGraph}}$ &
$\vcenter{\hbox{\supportNet{1}}}$
\end{tabular*}
\endgroup
\par\smallskip\noindent
Both colors in row $(t,x)$ occur at $p$. Only $\datum{3}$ occurs at $q$, so $y=\datum{2}$ stays uncircled.
We circle both positive entries in row $(t,z)$ since $z$ has no input places, even though $r$ is empty.

Since $\straddle_2(t,x)=0$, no edge joins $x=\datum{1}$ to $y=\datum{3}$. The edge from
$y=\datum{3}$ to $z=\datum{5}$ can skip $\datum{4}$ because $\straddle_4(t,y)=1$.
\end{example}

In a forward pass of the graph,
we mark the vertices reachable from the first layer. In a subsequent backward pass, we mark
those that can reach the last layer. Exactly the vertices on full paths
receive both marks. For each such vertex $(i,j)$ of $t$, add $(p,d_j)$ to
the next round's available pairs $\fire^{r+1}_U(M)$ if $\post_t(p,x_i)>0$.

\begin{example}\label{ex:finite-firing-passes}
In the graph of \cref{ex:finite-firing-graph}, the forward pass marks both
vertices in the first layer. From $x=\datum{2}$ it reaches $y=\datum{3}$
and then both vertices in the last layer. Starting from $z=\datum{4}$
and $z=\datum{5}$, the backward pass reaches $y=\datum{3}$ and then $x=\datum{2}$.
Only $x=\datum{1}$ lacks a backward mark, since it has no outgoing edge.

The two full paths represent $t(\datum{2},\datum{3},\datum{4})$ and
$t(\datum{2},\datum{3},\datum{5})$. The vertices for $z=\datum{4}$ and $z=\datum{5}$ each receive both marks, so we add
$(r,\datum{4})$ and $(r,\datum{5})$ to the available pairs, as shown on the right
in \cref{ex:finite-firing-graph}.
Only $r$ changes, and $t$ takes no input from $r$.
Thus the graph stays the same in the next round and $\fire_U^*(M)=\fire_U^1(M)$.
\end{example}

We continue through graph-construction and traversal rounds until the set stops growing. To compute $\erif_{U}^*(M')$, we
start from $\supp{M'}$ and interchange $\pre$ and $\post$. We prove the following in \cref{app:finite-firing}.

\begin{restatable}{lemma}{lemFiniteFiringGraph}\label{lem:finite-firing-graph}
Let $H$ be a family of histograms on $E$ and let $U=\compat{H}$.
Given the supports of $M$ and $M'$, the supports of $\pre_t$ and $\post_t$
for each $t\in T$, the sets of active rows
$A_j=\supp{\boldsymbol h_j}$ and the straddling supports
$S_j=\supp{\boldsymbol \straddle_j}$, we can compute $\fire_U^*(M)$ and
$\erif_U^*(M')$ in time polynomial in $|P|$, $|T|$, $k$ and $m$.
\end{restatable}

\subparagraph*{Checking reachability from histograms.}
We can now characterize the histograms induced by runs. 
For every $d_j\in E$, $(t,i)\in A_j$ and $p\in P$, consider the following
two \emph{firing tests}:
\begin{equation}\label{eq:finite-firing-tests}
 \begin{aligned}
 \pre_t(p,x_i)>0 &\ \Longrightarrow\ (p,d_j)\in \fire_{\compat{H}}^*(M),\\
 \post_t(p,x_i)>0 &\ \Longrightarrow\ (p,d_j)\in \erif_{\compat{H}}^*(M').
 \end{aligned}
\end{equation}

\begin{theorem}\label{thm:histogram-reachability}
Fix $M,M'$ and finite $\Gamma\subseteq E\subseteq \D$ with $\Gamma$ containing their data. Let $H$ be a family of histograms on $E$.
There is a run of $\mathcal N_E$ from $M$ to $M'$ inducing $H$ if and only if
$\Delta\boldsymbol h_j=M'(\cdot,d_j)-M(\cdot,d_j)$ at every $d_j\in E$
and both firing tests of \cref{eq:finite-firing-tests} hold.
\end{theorem}
\begin{proof}
Suppose a run $\rho$ induces $H$. Summing its firings gives the column
balances. Fix $d_j\in E$ and $(t,i)\in A_j$. By \cref{eq:histogram-state},
some firing of $t$ in $\rho$ assigns $d_j$ to $x_i$. Since every instance
fired by $\rho$ belongs to $U=\compat{H}$, induction along $\rho$ shows that all
input pairs of this firing belong to $\fire_U^*(M)$. This proves the
forward test. Applying the same argument to the reverse run proves the
backward test.

Conversely, by \cref{lem:histogram-compatibility}, choose a decomposition
of $H$ with support $U=\compat{H}$. The column balances give the state equation.
Fix $t(\boldsymbol a)\in U$ and write $a_i=d_{j_i}$ for each $i$.
By \cref{lem:histogram-compatibility}, $H_t(i,j_i)>0$, and so $(t,i)\in A_{j_i}$.
Thus, whenever $\pre_t(p,x_i)>0$, \cref{eq:finite-firing-tests} gives
$(p,a_i)\in\fire_U^*(M)$. Hence, the forward closure contains all input
pairs of $U$. Similarly, the backward closure contains all output pairs
of $U$. By \cref{lem:firing-closure}, $U$ is a firing set both from $M$
and, in the reverse net, from $M'$. \Cref{thm:fh} concludes the proof.
\end{proof}

\subsection{From dynamic programming to logic}\label{sec:dp-logic}

\Cref{lem:finite-firing-graph,thm:histogram-reachability} allow us to check, in
polynomial time, whether a given family of histograms is induced by a run
from $M$ to $M'$. To decide reachability we must determine whether such
a family exists.
We therefore want to express the firing tests as constraints on the
unknown histogram entries.
Following Blondin and Haase's approach for ordinary nets~\cite[Lem.~3.5 and Thm.~3.6]{DBLP:conf/lics/BlondinH17/LogicsContReachability},
we extend Hofman and Lasota's encoding of the state
equation~\cite[Sect.~6.1]{DBLP:conf/concur/HofmanL18/LinEquationsOrdered}
to include the firing tests. To accommodate the case where $E$ is
not fixed in advance (which will be handled in \cref{sec:block-compression}), we present an
encoding for dynamic programs given by monotone Boolean circuits.

\subparagraph*{Convex semi-linear Horn formulas.}
We use a fragment of Blondin and Haase's logic~\cite[Sect.~\mbox{III-A}]{DBLP:conf/lics/BlondinH17/LogicsContReachability},
closely related to Hofman and Lasota's \emph{$\Rightarrow$-systems}~\cite[Sect.~6.1]{DBLP:conf/concur/HofmanL18/LinEquationsOrdered}.
Our formulas are conjunctions of linear equations over $\nn$ and
implications of the form $\posimp{x}{y}$ between variables.
Over $\nn$, such an implication is equivalent to $x=0\lor y>0$.
A formula defines a relation on designated variables by existentially
quantifying all others.
Satisfiability of these formulas is decidable in polynomial
time~\cite[Thm.~3.3]{DBLP:conf/lics/BlondinH17/LogicsContReachability}.

\subparagraph*{Encoding monotone circuits.}
Consider a Boolean dynamic program whose inputs are predicates of the form
$x_i>0$, where the $x_i$ are nonnegative rational variables. Suppose that
each table entry is computed from these predicates and previously computed
entries using only conjunctions and disjunctions. We can represent this
computation by a monotone Boolean circuit, with one gate for each conjunction
or disjunction.

Write $\mathbb B=\{0,1\}$. A \emph{monotone Boolean circuit}
$\mathcal C\colon \mathbb B^I\to\mathbb B^O$ is a finite directed acyclic
graph. Each input $i\in I$ labels a source. All other sources
are labeled $0$ or $1$. Each remaining vertex is labeled AND or OR and applies
that operation to the values of its predecessors. We designate $|O|$ vertices
as outputs and index them by $O$. The size $|\mathcal C|$ of the circuit is the number of
vertices plus the number of edges.

We now show how to express, by a convex semi-linear Horn formula, that
certain outputs of such a circuit are true. To specify which outputs are
required, we use a vector $\boldsymbol y$ of nonnegative rational variables,
one per output. We require output $o$ to be true whenever $y_o>0$.
Later, in \cref{sec:finite-encoding}, we use histogram entries
to constrain $\boldsymbol y$ for each firing test.

\begin{restatable}{lemma}{lemCircuitEncoding}\label{lem:circuit-encoding}
Given a monotone Boolean circuit $\mathcal C\colon\mathbb B^I\to\mathbb B^O$,
we can construct, in logarithmic space, a convex semi-linear Horn formula
$\Psi_{\mathcal C}$ with $\O(|\mathcal C|)$ variable occurrences such that
for all $\boldsymbol x\in\nn^I$ and $\boldsymbol y\in\nn^O$,
\(
 \exists\boldsymbol z\,\Psi_{\mathcal C}(\boldsymbol x,\boldsymbol y,\boldsymbol z)
 \iff
 \bigwedge_{o\in O}\left(y_o>0\Rightarrow
 \mathcal C\big((x_i>0)_{i\in I}\big)_o=1\right).
\)
\end{restatable}

\noindent
The proof is a routine adaptation of Plaisted and Greenbaum's CNF
translation~\cite{PlaistedGreenbaum86}. We express the one-way implications
using positivity tests as in Blondin and Haase's encoding of
\emph{enabling}~\cite[Lem.~3.5]{DBLP:conf/lics/BlondinH17/LogicsContReachability}.

We identify a Boolean vector with the set of indices at which it is true.
Under this convention, the condition in \cref{lem:circuit-encoding} reads
$\supp{\boldsymbol y}\subseteq\mathcal C(\supp{\boldsymbol x})$.

Recall from \cref{sec:finite-firing} that each firing test requires computing
the least fixed point of the rule that adds available pairs. As we will see in
\cref{sec:finite-encoding}, one round of this computation can be represented
by a monotone Boolean circuit with the support of the initial marking as
a separate input. When we iterate the circuit from the empty set, monotonicity
ensures that each round can only add elements. We can therefore compute the
least fixed point by composing as many copies of the circuit as there are
elements that can be added, and then apply \cref{lem:circuit-encoding} to
the resulting circuit. Here too we use $\boldsymbol y$ to constrain the outputs.

\begin{restatable}{corollary}{corCircuitClosure}\label{cor:circuit-closure}
Let $F\colon 2^I\times 2^S\to 2^S$ be a monotone circuit. For each $U\subseteq I$, put
\[
  F^0(U)=\emptyset,\qquad F^{r+1}(U)=F(U,F^r(U)),\qquad
  F^*(U)=\bigcup_{r\ge 0} F^r(U).
\]
The map $U\mapsto F^*(U)$ has a monotone circuit of size $\O(|S|\cdot |F|+|I|)$.
The same bound holds for the number of variables in a
convex semi-linear Horn formula for $\supp{\boldsymbol y}\subseteq F^*(\supp{\boldsymbol x})$.
\end{restatable}

\subsection{Encoding reachability on a finite data set}\label{sec:finite-encoding}

The sets of active rows $A_j$ tell us which histogram entries are positive. However, on their own, they do not determine which edges can skip a column. For instance,
in \cref{ex:finite-firing-graph} the edge from $x=\datum{1}$ to $y=\datum{3}$ is ruled
out by $\straddle_2(t,x)=0$. If instead we give coefficient $1/2$ to each of
$t(\datum{1},\datum{2},\datum{4})$, $t(\datum{2},\datum{3},\datum{5})$ and
$t(\datum{1},\datum{3},\datum{4})$, the same entries are positive, yet
$\straddle_2(t,x)=1/2$ and the edge is allowed.

We impose the linear constraints from \cref{eq:prefix} to determine the
straddling values from the histogram entries. The circuit takes membership
in $A_j$, $S_j$ and $C$ as separate input bits. It uses these bits to decide
which vertices to retain (\cref{eq:finite-vertex}) and which edges to draw
between them (\cref{eq:finite-intervening}). As it constructs the graph
layer by layer, it also computes the forward marks.

\begin{example}
\label{ex:finite-encoding-gate}Consider $t(x,y,z)\colon p_x+q_y\mapsto r_z$ with $x<y<z$.
The set of available pairs is $C=\{(p,\datum{1}),(p,\datum{2}),(q,\datum{3})\}$.
The circuit on the right computes the forward mark for $y=\datum{3}$ in
the graph on the left (\cref{ex:finite-firing-graph}). Solid wires carry $1$ and dashed wires carry $0$.
\begin{center}
\small
\firingGraph[compact firing graph]\hfill
\begin{tikzpicture}[x=1mm,y=-1mm,baseline=(current bounding box.center),
  inp/.style={anchor=east,inner sep=1.2pt},
  gate/.style={circle,minimum size=5.65mm,inner sep=0pt,draw=live,line width=.75pt,
      text=live,font=\normalsize},
  on/.style={-{Stealth[length=1.45mm,width=1.18mm]},line width=.75pt,draw=live},
  off/.style={on,draw=black!57,densely dashed},
  tag/.style={font=\small,inner sep=1pt}]
\definecolor{live}{RGB}{13,77,132}
\node[inp] (a1) at (0,0) {$(t,x)\in A_1$};
\node[inp] (c1) at (0,4.5) {$(p,\datum{1})\in C$};
\node[inp] (s) at (0,9.5) {$(t,x)\in S_2$};
\node[inp] (a2) at (0,14.5) {$(t,x)\in A_2$};
\node[inp] (c2) at (0,19) {$(p,\datum{2})\in C$};
\node[inp] (a3) at (0,24) {$(t,y)\in A_3$};
\node[inp] (c3) at (0,28.5) {$(q,\datum{3})\in C$};
\node[gate] (x1) at (8,2.25) {$\land$};
\node[gate] (x2) at (8,16.75) {$\land$};
\node[gate] (y3) at (8,26.25) {$\land$};
\node[gate,draw=black!55,text=black!75] (skip) at (26,5.9) {$\land$};
\node[gate] (either) at (41,11.3) {$\lor$};
\node[gate] (mark) at (54,19) {$\land$};
\foreach \u/\v in {a1/x1,c1/x1,a2/x2,c2/x2,a3/y3,c3/y3}
 \draw[on] (\u.east) -- (\v);
\draw[on] (x1) -- node[tag,above=.8mm] {$x=\datum{1}$} (skip);
\draw[off] (s.east) -- (skip);
\draw[off] (skip) -- node[tag,above=.75mm] {$q_1$} (either);
\draw[on] (x2) -- node[tag,pos=.22,above=.65mm] {$x=\datum{2}$}
   node[tag,pos=.81,below=.7mm] {$q_2$} (either);
\draw[on] (either) -- node[tag,above=1mm] {$q_{\lor}$} (mark);
\draw[on] (y3) -- node[tag,pos=.16,above=.75mm] {$y=\datum{3}$} (mark);
\draw[on] (mark) -- (60,19) node[anchor=west,align=center,inner sep=1pt] {$y=\datum{3}$\\marked};
\end{tikzpicture}
\end{center}
\noindent
The three leftmost AND gates test whether to retain the vertices for
$x=\datum{1}$, $x=\datum{2}$ and $y=\datum{3}$. All three entries are circled,
so each gate outputs $1$. Both vertices in the first layer are therefore marked.
An edge from $x=\datum{1}$ to $y=\datum{3}$ would skip $\datum{2}$.
Since $\straddle_2(t,x)=0$, we omit this edge and the test $(t,x)\in S_2$
returns $0$. The edge from $x=\datum{2}$ to $y=\datum{3}$ skips no column.
Thus, the OR gate receives $0$ and $1$, and the final AND gate marks $y=\datum{3}$.

In the encoding of \cref{lem:circuit-encoding}, the auxiliary variables
$q_1$ and $q_2$ correspond to the inputs of the OR gate, and $q_{\lor}$ to its output.
The AND gate on the first branch imposes $\posimp{q_1}{\straddle_2(t,x)}$,
so $q_1=0$. The OR gate imposes $s=q_1+q_2$ and $\posimp{q_{\lor}}{s}$.
Taking $q_2=1$ and $s=1$ allows us to set $q_{\lor}=1$.
\end{example}

In each round, the circuit computes each forward and backward mark only once.
For instance, in \cref{ex:finite-encoding-gate}, the forward mark for
$y=\datum{3}$ serves to compute those for both $z=\datum{4}$ and $z=\datum{5}$.
Each vertex with both marks contributes its output pairs to the next round.

For the forward test, we specify $\boldsymbol y$ in \cref{cor:circuit-closure}
by setting
\begin{equation}\label{eq:finite-requirements}
 y(p,d_j)=\sum_{(t,i):\,\pre_t(p,x_i)>0} h_j(t,i).
\end{equation}
Thus, $y(p,d_j)>0$ exactly when some positive entry requires $(p,d_j)$ as an
input. For the reverse test, we start from $M'$ and exchange $\pre$ and
$\post$, including in \cref{eq:finite-requirements}.

Applying \cref{cor:circuit-closure} to both circuits gives convex semi-linear
Horn formulas for the two firing tests in \cref{eq:finite-firing-tests}.
Both formulas share the variables for the histogram entries and straddling
values. We conjoin them with the linear constraints requiring equal row
totals within each $H_t$, defining the straddling values (\cref{eq:prefix})
and expressing the state equation (\cref{eqn:marking-change}).
By \cref{thm:histogram-reachability}, the resulting formula characterizes
reachability.

\begin{restatable}{theorem}{thmFiniteEncoding}\label{thm:finite-encoding}
Given an ordered data Petri net $\mathcal N$ and a finite set $E$ of data,
one can construct in polynomial time a convex semi-linear Horn formula
$\Psi_E$ such that for all markings $M$ and $M'$ supported on $E$, it is the case that
\(
 M|_E\reach M'|_E\text{ in }\mathcal N_E
 \iff
 \exists\boldsymbol z\,\Psi_E(M|_E,M'|_E,\boldsymbol z).
\)
\end{restatable}

\noindent
We give the full encoding in \cref{app:circuit-encoding}. It then follows from \cite[Thm 3.3]{DBLP:conf/lics/BlondinH17/LogicsContReachability} that:
\begin{corollary}\label{cor:finite-ptime}
Given $\mathcal N$, an explicitly listed finite set $E$ and markings
$M$ and $M'$ supported on $E$, reachability in $\mathcal N_E$ is decidable
in polynomial time.
\end{corollary}

Now, for our main contribution, we show how to remove the assumption that $E$ is given.

\section{Reachability via compressed histograms}\label{sec:block-compression}

The encoding of \cref{thm:finite-encoding} uses one histogram column per
datum in $E$. Consider again the run of \cref{ex:distance} over $\Q$ with
$b=\datum{2}$ and $n\geq 1$. In its histogram, the columns corresponding to
the $2^n-1$ intermediate data all have the same entries as the column at
$\datum{3/2}$ in \cref{ex:scan}. Indeed, each intermediate datum is assigned
to $z$ in one firing and to $y$ in the next.
More generally, we call a maximal sequence of consecutive histogram columns
in a gap with the same set of active rows $A_j$ a \emph{block}. The intermediate
columns in our example form a single block. Its active rows are $(t,y)$ and $(t,z)$.
We will summarize each block by its row totals and its incoming and outgoing
cut balances.

Recall that the transitions share $k=|X|$ variables, so the stacked histogram
has $k|T|$ rows. In \cref{sec:block-support}, we show that whenever the state
equation has a solution, it has one whose histogram has at most $2k|T|-1$
blocks per infinite gap. Moreover, if $M$ reaches $M'$, then there is a run from
$M$ to $M'$ whose rational Parikh image induces a histogram with the same
block bound. In \cref{sec:block-data}, we show how to expand a block summary
back into columns. We check the state equation in \cref{sec:compressed-state}
and both firing tests in \cref{sec:block-firing}. Finally, \cref{sec:compressed-encoding}
encodes these checks in logic and establishes $\mathsf P$-completeness over $\Q$.

Throughout the section, we fix a finite set $\Gamma \supseteq \data(M) \cup \data(M')$, and assume that $
    |G|\in\{0,\infty\}$ for each gap $G$ of $\Gamma$.
For concreteness, we can also suppose that $\mathbb{D}$ is $\mathbb{Q}$.

\subsection{Active rows and the number of blocks}\label{sec:block-support}

For a coefficient function $\Phi$, let $\data(\Phi)$ be the set of data
assigned by the instances of $\supp{\Phi}$. We consider its histogram $(H_t)_{t \in T}$ over
$E=\Gamma\cup\data(\Phi)$. 
We say that $\Phi$ has \emph{gap-contiguous rows} if, within each gap of $\Gamma$, the columns in which a row is active form a possibly empty interval. Formally, we require $A_j \cap A_\ell \subseteq A_s$, whenever  $j < s < \ell$ and $d_j,d_s,d_\ell$ belong to the same gap of $\Gamma$.

\begin{example}\label{ex:contiguous}
Over $\Q$, let $\Gamma=\{\datum{0},\datum{8}\}$ and consider a transition
$t$ with $x<y$. We display only the histogram columns in the gap
$(\datum{0},\datum{8})$.
Let $\Phi$ assign coefficient one to $t(\datum{1},\datum{2})$ and
$t(\datum{3},\datum{4})$. As the histogram on the left shows, $\Phi$ does
not have gap-contiguous rows. For $s \in [0..3]$, let $\iota_s$ map each
$d\in\data(\Phi)$ to $d+s$. On the right, we show the histogram of the average
$\Phi'=\frac14\sum_{s=0}^3\iota_s(\Phi)$.
\begin{center}
\small
\newcommand{\rowHistogram}[4]{%
  \vcenter{\hbox{\begin{tikzpicture}[histogram,x=8mm]
    \foreach \i/\a/\b in {#2}
      \draw[rounded corners=2pt,fill=black!6,draw=black!65]
        (\a-.43,-.65*\i-.24) rectangle (\b+.43,-.65*\i+.24);
    \node[anchor=east] at (0,0) {$d_j$};
    \foreach \j in {1,...,#1} \node at (\j,0) {$\datum{\j}$};
    \draw (.25,.28) -- (.25,-1.6) (-1.45,-.3) -- (#1+.5,-.3);
    \foreach \i/\var in {1/x,2/y}
      \node[anchor=east] at (0,-.65*\i) {$(t,\var)$};
    \foreach \v [count=\j] in {#3} \node at (\j,-.65) {$\v$};
    \foreach \v [count=\j] in {#4} \node at (\j,-1.3) {$\v$};
  \end{tikzpicture}}}%
}
$\rowHistogram{4}{1/1/1,1/3/3,2/2/2,2/4/4}{1,0,1,0}{0,1,0,1}%
\quad\longrightarrow\quad
\rowHistogram{7}{1/1/6,2/2/7}
  {\frac14,\frac14,\frac24,\frac24,\frac14,\frac14,0}
  {0,\frac14,\frac14,\frac24,\frac24,\frac14,\frac14}$
\end{center}
Each datum maps to four consecutive columns including the one at $\datum{4}$.
Thus, $\Phi'$ has gap-contiguous rows. Each row still sums to $2$, preserving
the total effect over the gap.
\end{example}

We generalize the averaging argument of \cref{ex:contiguous} in \cref{app:contiguous}.

\begin{restatable}{lemma}{lemContiguous}\label{lem:contiguous}
If the state equation from $M$ to $M'$ has a solution, then it has a solution
with gap-contiguous rows. Moreover, if $M$ reaches $M'$, then some run from
$M$ to $M'$ has a rational Parikh image with gap-contiguous rows.
\end{restatable}

In \cref{ex:contiguous}, $k=2$ and $|T|=1$. The histogram of $\Phi'$ has $2k|T|-1=3$
blocks in $(\datum{0},\datum{8})$. Their sets of active rows are $\{(t,x)\}$, $\{(t,x),(t,y)\}$ and $\{(t,y)\}$, respectively.
The following bound holds for every coefficient function with gap-contiguous rows.

\begin{lemma}\label{lem:homogeneous-blocks}
Let $\Phi$ have gap-contiguous rows. In every infinite gap of $\Gamma$,
the histogram of $\Phi$ has at most $2k|T|-1$ blocks.
\end{lemma}

\begin{proof}
Fix an infinite gap $G$ of $\Gamma$ and write
$\data(\Phi)\cap G=\{d_1<\cdots<d_n\}$. We may assume $n>0$.
Since $\Phi$ has gap-contiguous rows, the columns of $G$ in which a given row is active
form an interval. The set of active rows can change between $d_\ell$
and $d_{\ell+1}$ only if some interval ends at $d_\ell$ or begins at
$d_{\ell+1}$. At least one interval begins at $d_1$ and one ends at $d_n$.
Neither endpoint contributes a change within $G$. With at most $k|T|$
intervals, we obtain at most $2k|T|-2$ changes and hence at most
$2k|T|-1$ blocks.
\end{proof}

\subsection{Block totals and their expansions}\label{sec:block-data}

By \cref{lem:contiguous,lem:homogeneous-blocks}, we need at most $2k|T|-1$ blocks
per infinite gap, but one block may span exponentially many columns. We keep
only its row totals and the cut balances at its two ends. Linear equations and
positivity implications characterize these summaries. Each summary can be
realized by sufficiently many columns with identical entries. This yields a
polynomial-size convex semi-linear Horn formula for the state equation.

The \emph{summary} of a block $J$ spanning columns $a$ to $b$ consists of its
row totals and its incoming and outgoing cut balances, given by
\(
 (\boldsymbol h_J,\boldsymbol \cut^{in}_J,\boldsymbol \cut^{out}_J)
 =\left(\sum_{j=a}^b\boldsymbol h_j,\ \boldsymbol \cut_a,\ \boldsymbol \cut_{b+1}\right),
\)
where the row totals are indexed by $T \times [1..k]$ and the cut balances
by $T \times [1..k)$.

Since neither $M$ nor $M'$ contains tokens carrying data from a gap,
\cref{lem:histogram-columns} gives $\Delta\boldsymbol h_j=\boldsymbol 0$
for each column of $J$.
Summing over $J$ and applying \cref{eq:scan} gives
\begin{equation}\label{eq:block-arithmetic}
  \Delta \boldsymbol{h}_J = \boldsymbol{0}, \qquad
  \boldsymbol{\cut}^{out}_J = \boldsymbol{\cut}^{in}_J - \boldsymbol{h}^-_J + \boldsymbol{h}^+_J.
\end{equation}
Fix $t\in T$ and $i\in[1..k)$. Since the same rows are active throughout $J$,
$h_J(t,i+1)>0$ implies $h_a(t,i+1)>0$. Thus, some instance with positive coefficient assigning $d_a$ to $x_{i+1}$ must assign an earlier datum to $x_i$, so the
incoming cut balance is positive. The last column gives the symmetric
condition on the outgoing cut balance. Thus,
\begin{equation}\label{eq:block-boundary}
  \boldsymbol{h}_J(t, i+1) > 0 \implies \boldsymbol{\cut}^{in}_J(t, i) > 0, \qquad
  \boldsymbol{h}_J(t, i) > 0 \implies \boldsymbol{\cut}^{out}_J(t, i) > 0.
\end{equation}

\begin{example}\label{ex:block-summary}
In the right-hand histogram of \cref{ex:contiguous}, the middle block $J$ spans $\datum{2}$ to $\datum{6}$.
Each row totals $7/4$. The column at $\datum{1}$ gives $\boldsymbol{\cut}^{in}_J(t,1)=1/4-0=1/4$,
so $\boldsymbol{\cut}^{out}_J(t,1)=1/4-7/4+7/4=1/4$ by \cref{eq:block-arithmetic}.
Both balances are positive, as \cref{eq:block-boundary} requires.
Note that scanning $J$ as a single column gives a straddling value of $1/4-7/4=-3/2$.
Splitting both totals evenly among $n$ columns keeps the cut balance at $1/4$,
and each straddling value is $1/4-7/(4n)$, so it becomes positive when $n\geq8$.
\end{example}

Recall that the graph construction of \cref{sec:finite-firing} uses the active
rows to retain vertices and the straddling supports to add edges. To perform
the firing tests without expanding the blocks, we need to recover both from
their summaries. The active rows are precisely those with positive totals.
For the straddling supports, we will show that it suffices to
consider sufficiently wide uniform expansions.

Fix a nonnegative rational summary satisfying \cref{eq:block-arithmetic,eq:block-boundary}.
For $n \geq 3$, the \emph{uniform $n$-expansion}\footnote{Note that Hofman
and Lasota also split columns~\cite[Claim~5.1]{DBLP:conf/concur/HofmanL18/LinEquationsOrdered}, but they only need to
preserve the linear constraints, not the supports of the straddling values.} of $J$
consists of $n$ columns $\boldsymbol{h}_j = \boldsymbol{h}_J / n$. Starting with
the incoming cut balances $\boldsymbol{\cut}^{in}_1 = \boldsymbol{\cut}^{in}_J$,
use \cref{eq:scan} to compute $\boldsymbol{\straddle}_j$ and
$\boldsymbol{\cut}^{in}_{j+1}$. Write
$F_J,I_J,L_J$ for its first column, its interior columns, and its last column.

\begin{lemma}\label{lem:block-expansion}
The uniform $n$-expansion preserves the set of active rows $\supp{\boldsymbol h_J}$
and the outgoing cut balances $\boldsymbol \cut^{out}_J$. For large enough $n$,
all straddling values are nonnegative and
\begin{equation}\label{eq:block-straddle-types}
 S_{F_J}=\supp{\boldsymbol \cut^{in}_J},\qquad
 S_{I_J}=\supp{\boldsymbol \cut^{in}_J+\boldsymbol \cut^{out}_J},\qquad
 S_{L_J}=\supp{\boldsymbol \cut^{out}_J}.
\end{equation}
\end{lemma}

\begin{proof}
In each column $\boldsymbol h_J/n$, the set of active rows is $\supp{\boldsymbol h_J}$.
Fix $t\in T$ and $i\in[1..k)$ and omit the coordinate $(t,i)$ throughout.
By \cref{eq:scan,eq:block-arithmetic}, each column changes the cut balance by
$(h_J^+-h_J^-)/n=(\cut_J^{out}-\cut_J^{in})/n$.
After $n$ columns the balance is therefore $\cut_J^{out}$.
At column $j$, subtracting $h_J^-/n$ from the balance after $j-1$ columns gives
\begin{equation}\label{eq:expanded-straddle}
 \straddle_j=\cut_J^{in}+\frac{j-1}{n}(\cut_J^{out}-\cut_J^{in})-\frac{h_J^-}{n}
 \qquad(1\le j\le n).
\end{equation}
If both cut balances are positive, the balance before each column lies between
them. Thus, all straddling values are positive once
$h_J^-/n<\min(\cut_J^{in},\cut_J^{out})$.

If $\cut_J^{in}=0$, then \cref{eq:block-boundary} gives $h_J^-=0$, so
$\straddle_j=(j-1)\cut_J^{out}/n$.
If $\cut_J^{out}=0$, then \cref{eq:block-arithmetic,eq:block-boundary}
give $h_J^+=0$ and $h_J^-=\cut_J^{in}$, so $\straddle_j=(n-j)\cut_J^{in}/n$.
In particular, if both cut balances vanish, all straddling values are zero.
Taking $n$ large enough for all coordinates gives \cref{eq:block-straddle-types}.
\end{proof}

Importantly, we can compute all three straddling supports without choosing
$n$, even when realizing them requires exponentially many columns.

\begin{example}\label{ex:expansion-width}
Consider the run of \cref{ex:distance} over $\Q$ with $b=\datum{2}$ and $n\geq2$.
The $2^n-1$ intermediate columns form a single block $J$. Rows $(t,y)$ and
$(t,z)$ each total $2^n-1$. Only the first firing assigns $y$ a datum before
$J$ and $z$ a datum in $J$. Similarly, only the last firing assigns $y$ a
datum in $J$ and $z$ a datum after $J$. Thus, the incoming and outgoing cut
balances for $(y,z)$ are both one.
For the uniform $N$-expansion, \cref{eq:expanded-straddle} gives
$\straddle_j(t,2)=1-(2^n-1)/N$ throughout. At $N=2^n-1$ we recover the original
histogram with all these values zero. They become positive when $N\geq 2^n$.
\end{example}

\subsection{The state equation for compressed histograms}\label{sec:compressed-state}

A \emph{compressed histogram} has one column $\boldsymbol h_g$ for each
$g\in\Gamma$. In each infinite gap, it has an ordered
sequence of at most $2k|T|-1$ triples
$(\boldsymbol h_J,\boldsymbol \cut^{in}_J,\boldsymbol \cut^{out}_J)$
representing block summaries.

Let $\chist(M,M')$ consist of all such histograms satisfying
\cref{eqn:marking-change,eq:scan} at fixed data and
\cref{eq:block-arithmetic,eq:block-boundary} on block summaries. All entries, cut balances
and straddling values must be nonnegative rationals. The outgoing cut balances
of each column or block must match the incoming ones of the next. The initial
and final cut balances must be zero.

\begin{lemma}\label{lem:compressed-state}
The state equation from $M$ to $M'$ has a solution if and only if
$\chist(M,M')\ne\emptyset$.
\end{lemma}
\begin{proof}
Given a solution, use \cref{lem:contiguous,lem:homogeneous-blocks} to obtain
one with at most $2k|T|-1$ blocks per gap. Replacing each block by its summary
gives a member of $\chist(M,M')$.

Conversely, let $\widehat H\in\chist(M,M')$. We show that its block summaries can be
realized simultaneously by a histogram induced by a solution of the state equation.
Keep the fixed columns and expand each summary uniformly to a common width $n$.
Each infinite gap provides enough data for the new columns, which have zero
effect by \cref{eq:block-arithmetic}. For large enough $n$,
\cref{lem:block-expansion} ensures nonnegative straddling values and preserves
the outgoing cut balances. Since the cut balances match at every boundary,
\cref{lem:histogram-columns} gives a solution.
\end{proof}

As in \cref{sec:compat}, the state equation alone does not guarantee reachability.
We now show how to perform both firing tests directly on compressed histograms.

\subsection{Testing firing sets on compressed histograms}\label{sec:block-firing}

Fix $\widehat H\in\chist(M,M')$. Form the ordered list $\Lambda$ of \emph{types} by
keeping each fixed datum $g\in\Gamma$ and replacing each block summary $J$ by $F_J<I_J<L_J$.
In a sufficiently wide uniform $n$-expansion of $J$ spanning columns $a,\ldots,b$,
where $n=b-a+1$, these types represent column $a$, the interior columns and
column $b$, respectively.
At $g \in \Gamma$, use $A_g=\supp{\boldsymbol h_g}$ and $S_g=\supp{\boldsymbol\straddle_g}$.
Since each column of the expansion equals $\boldsymbol h_J/n$, the three types
have the same active rows
$A_{F_J}=A_{I_J}=A_{L_J}=\supp{\boldsymbol h_J}$.
Their straddling supports are given by \cref{eq:block-straddle-types} of
\cref{lem:block-expansion}.  \cref{eq:scan} gives
$\boldsymbol\straddle_b=\boldsymbol\cut^{out}_J-\boldsymbol h_J^+/n$.
By \cref{eq:block-boundary}, the subtracted term vanishes wherever
$\boldsymbol\cut^{out}_J$ does, and for large enough $n$ all positive coordinates
remain positive.

\subparagraph*{Computing the closure.}
To check the two firing tests, we follow the procedure of \cref{sec:finite-firing},
using types instead of individual data. For the forward closure,
let $C=\supp{M}$. In each round, we build a layered graph for each transition
$t\in T$, where a vertex $(i,\lambda)$ represents assigning a datum of type
$\lambda$ to $x_i$. As in \cref{eq:finite-vertex}, we retain $(i,\lambda)$ if
$(t,i)\in A_\lambda$ and every input place $p$ for $x_i$ satisfies $(p,\lambda)\in C$.
Then, draw an edge $(i,\lambda)\to(i+1,\mu)$ if
\begin{equation}\label{eq:block-intervening-types}
 \bigl(\lambda<\mu\ \text{or}\ \lambda=\mu=I_J\ \text{for some }J\bigr)
 \quad\text{and}\quad (t,i)\in S_\nu\ \text{for every }\lambda<\nu<\mu.
\end{equation}
The only change to \cref{eq:finite-intervening} is that two consecutive
variables may use the same interior type $I_J$. In an
expansion of $J$, we can assign them distinct data in increasing order.

\begin{example}\label{ex:expanded-block}
Take \cref{ex:distance} with $b=\datum{2}$ and $n=2$. Recall that $t\colon p_y\mapsto p_z+c_x$
with $x<y<z$, $M=p_{\datum{1}}$ and $M'=p_{\datum{2}}+4c_{\datum{0}}$.
In the order $(x,y),(y,z)$, the incoming and outgoing cut balances of $J$
are $(3,1)$ and $(0,1)$, respectively.
In the original histogram of \cref{ex:expansion-width}, the block $J$ consists
of three columns, each with straddling value zero for $(y,z)$. In any sufficiently
wide uniform expansion, this value is positive throughout $J$.

At fixed data, we display the histogram entries and straddling values as before.
Within $J$, we show only whether each value is positive, since the values can
vary with the width of the expansion. We show all edges in round one (left)
and one full path in round two (right).
\begingroup
\definecolor{graphblue}{RGB}{13,77,132}
\newcommand{\positiveentry}{{>}0}
\newcommand{\typegraph}[1]{%
\begin{tikzpicture}[font=\small,x=7.6mm,y=-6.9mm,baseline=(current bounding box.center),
  vertex/.style={draw=graphblue,circle,minimum size=5.6mm,outer sep=.3pt,
    inner sep=0pt,line width=.9pt,line cap=round,dash pattern=on 0pt off 1.9pt},
  arc/.style={draw=graphblue,line width=1pt,line cap=round,
    dash pattern=on 0pt off 2.15pt,-{Stealth[length=1.85mm,width=1.55mm]},
    shorten <=.7pt,shorten >=.45pt}]
  \node[anchor=east,inner xsep=.5em] (labels) at (.5,4.46) {$\straddle(t,x)$};
  \node at (labels.center |- 0,5.07) {$\straddle(t,y)$};
  \node at (labels.center |- 0,.10) {$\lambda$};
  \draw[thin] (labels.west |- 0,.46)--(6.5,.46)
      (labels.west |- 0,4.12)--(6.5,4.12) (.5,-.21)--(.5,5.37);
  \foreach \j/\d in {1/0,2/1,6/2}
    \node[rounded corners=.3em,inner sep=.15em,fill=datum\d,font=\ttfamily]
      at (\j,.10) {\d};
  \foreach \j/\lab in {3/F,4/I,5/L} \node at (\j,.10) {$\lab_J$};
  \foreach \i/\var in {1/x,2/y,3.57/z}
    \node at (labels.center |- 0,\i) {$(t,\var)$};
  \foreach \i/\j in {1/2,1/3,1/4,1/5,1/6,2/1,2/6,3.57/1,3.57/2}
    \node[black!60] at (\j,\i) {$0$};
  \foreach \j/\a/\b in {1/0/0,2/3/0,3/\positiveentry/\positiveentry,
      4/\positiveentry/\positiveentry,5/0/\positiveentry,6/0/0}{
    \node at (\j,4.46) {$\a$};
    \node at (\j,5.07) {$\b$};}
  \node[vertex] (x) at (1,1) {$4$};
  \node[vertex] (y) at (2,2) {$1$};
  \foreach \j in {3,4,5} \node[vertex] (z\j) at (\j,3.57) {$\positiveentry$};
  \node[vertex] (z6) at (6,3.57) {$1$};
  \ifnum#1=1
    \foreach \j in {3,4,5} \node at (\j,2) {$\positiveentry$};
    \draw[arc] (x) -- (y);
    \draw[arc] (y) to[out=-73,in=140] (z3);
    \draw[arc] (y) .. controls (2.74,2.91) and (3.4,2.86) .. (z4);
    \draw[arc] (y) .. controls (3.3,2.88) and (4.38,2.62) .. (z5);
    \draw[arc] (y) .. controls (3.6,2.6) and (5.55,2.27) .. (z6);
  \else
    \foreach \j in {3,4,5} \node[vertex] (y\j) at (\j,2) {$\positiveentry$};
    \draw[arc] (x) .. controls (1.97,1.56) and (3.15,1.27) .. (y4);
    \draw[arc] (y4) -- (z4);
  \fi
\end{tikzpicture}}
\par\smallskip\noindent
\makebox[\linewidth]{\typegraph{1}\hspace{5mm}\typegraph{2}}
\endgroup
\par\smallskip\noindent
Initially, $p$ has only color $\datum{1}$, so we circle this entry
in row $(t,y)$. Neither $x$ nor $z$ has an input place. The edge from $y=\datum{1}$ to $z=L_J$ can skip $F_J$ and $I_J$
since $(t,y)$ is in $S_{F_J}$ and $S_{I_J}$.
\end{example}

As in \cref{sec:finite-firing}, forward and backward passes mark
vertices on full paths. To get $C$ for the next round, add $(p,\lambda)$
for each doubly marked $(i,\lambda)$ of $t$ with $\post_t(p,x_i)>0$.
Write $\fire_{\widehat H}^*(M)$ for the fixed point; $\erif_{\widehat H}^*(M')$ for
the one we get from $\supp{M'}$ in the reverse net.

\begin{example}\label{ex:type-passes}
On the left in \cref{ex:expanded-block}, every circled entry receives both
marks. We add $c$ at $\datum{0}$ and $p$ at $F_J,I_J,L_J,\datum{2}$.
In the next round, we also circle the three entries for $y$ in $J$.
The path on the right assigns $y$ and $z$ to two interior columns in order.
There is no edge from $y=F_J$ to $z=F_J$, since only one column is first.
No new pair is added.
In the reverse net of \cref{ex:distance}, the paths $\datum{0}\to\lambda\to\datum{2}$ give $p$ at
every $\lambda\in\{\datum{1},F_J,I_J,L_J\}$ in the first round.
\end{example}

\subparagraph*{Checking reachability from compressed histograms.}
We adapt the firing tests of \cref{eq:finite-firing-tests} to compressed histograms.
As before, we check that the input pairs are available from $M$ and the output
pairs from $M'$ in the reverse net. Although we compute both closures on all
types, we will show that it suffices to perform these tests at the fixed data
and at the first and last columns of each block.
Thus, for each $\lambda\in\Gamma$ or $\lambda\in\{F_J,L_J\}$ for some block $J$,
each $(t,i)\in A_\lambda$ and each $p\in P$, we require
\begin{equation}\label{eq:block-firing-tests}
 \begin{aligned}
 \pre_t(p,x_i)>0 &\ \Longrightarrow\ (p,\lambda)\in\fire_{\widehat H}^*(M),\\
 \post_t(p,x_i)>0 &\ \Longrightarrow\ (p,\lambda)\in\erif_{\widehat H}^*(M').
 \end{aligned}
\end{equation}

\begin{restatable}{lemma}{lemEndpointSufficiency}\label{lem:endpoint-sufficiency}
Let $\widehat H\in\chist(M,M')$. If a histogram $H$ with the fixed columns and block
summaries of $\widehat H$ passes the forward test in \cref{eq:finite-firing-tests},
then $\widehat H$ passes the forward test in \cref{eq:block-firing-tests}.
Conversely, if $\widehat H$ passes the latter test, every sufficiently wide uniform
expansion of $\widehat H$ passes the former. The same holds for the reverse tests.
\end{restatable}

The first implication is straightforward. For the converse, fix a sufficiently wide uniform expansion $H_n$ of $\widehat H$.
By the proof of \cref{lem:compressed-state}, $H_n$ already satisfies the column
balances. We lift full paths in the graphs on $\widehat H$ to full paths in the
graphs on $H_n$ by induction on the rounds of the forward closure computation.
For each pair $(p,\lambda)$ available after $r$ rounds on $\widehat H$, we
establish a range of data at which $p$ is available after $r$ rounds on $H_n$.

Suppose the forward test of \cref{eq:block-firing-tests} requires both
$(p,F_J)$ and $(p,L_J)$. Consider a full path justifying the addition of
$(p,F_J)$ to $C$. It contains a vertex $(i,F_J)$ of some transition $t$ with
$\post_t(p,x_i)>0$. By \cref{eq:block-intervening-types}, $x_i$ is the first
variable assigned to $J$. We assign it the first datum of $J$ and the
remaining variables in $J$ the largest possible data respecting their order
and the induction hypothesis. Keeping these other assignments fixed, we can
now move the assignment of $x_i$ to the right as long as its inputs remain
available and the variable order is preserved. Symmetrically, for $(p,L_J)$,
we start at the last datum of $J$, assign the preceding variables the smallest
possible data and move to the left. Each position $d_j$ reached in either
direction gives a full path witnessing the availability of $(p,d_j)$. For
sufficiently wide expansions, the two ranges overlap (see \cref{app:transport}),
so $(p,d_j)$ is available for every datum $d_j$ in $J$, as required by
\cref{eq:finite-firing-tests}. The same argument applies to the reverse test.

\begin{example}\label{ex:transport}
Consider two variants of the transition of
\cref{ex:distance}, $t\colon q_z\mapsto p_y+c_x$ and $u\colon q_y\mapsto p_z+c_x$,
with $x<y<z$. Give each the compressed histogram of \cref{ex:expanded-block}
and expand $J$ uniformly to $d_1<\cdots<d_5$.
Suppose $q$ is available exactly on $J$, and $p$ nowhere.
The same path $\datum{0}\to F_J\to L_J$ gives $p$ at $F_J$ for $t$ and at $L_J$ for $u$.
Since the straddling value for $(y,z)$ is $1-3/5=2/5$ throughout $J$, we can
skip any intervening columns.
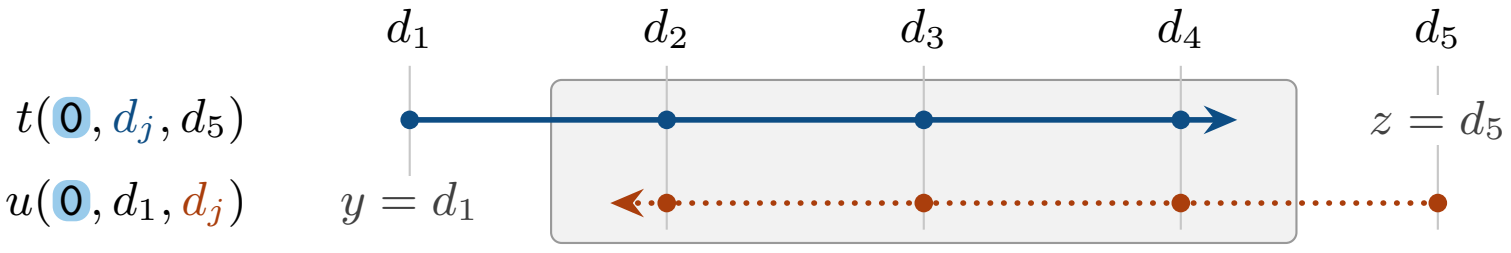
\begin{center}
\begin{tikzpicture}[x=17mm,y=5.5mm,font=\small,
    sweep/.style={line width=1.05pt,line cap=round,
      -{Stealth[length=2.2mm,width=1.85mm]}},
    fixed/.style={font=\small,text=black!75,fill=white,inner sep=1pt}]
  \definecolor{rightward}{RGB}{13,77,132}
  \definecolor{leftward}{RGB}{170,62,12}
  \draw[fill=black!5,draw=black!40,thin,rounded corners=2pt]
    (1.55,-.48) rectangle (4.45,1.48);
  \foreach \j in {1,...,5} {
    \node at (\j,2.1) {$d_{\j}$};
    \draw[thin,black!22] (\j,1.65)--(\j,-.32);}
  \node[anchor=east] at (.44,1) {$t(\datum{0},{\color{rightward}d_j},d_5)$};
  \node[anchor=east] at (.44,0) {$u(\datum{0},d_1,{\color{leftward}d_j})$};
  \node[fixed] at (5,1) {$z=d_5$};
  \node[fixed] at (1,0) {$y=d_1$};
  \draw[sweep,rightward] (1,1)--(4.22,1);
  \draw[sweep,leftward,dash pattern=on 0pt off 2.45pt] (5,0)--(1.78,0);
  \foreach \j in {1,2,3,4} \fill[rightward] (\j,1) circle (1.75pt);
  \foreach \j in {2,3,4,5} \fill[leftward] (\j,0) circle (1.75pt);
\end{tikzpicture}
\end{center}
\noindent
For $t$, fix $z=d_5$ and move $y$ to the right (solid arrow).
For $u$, fix $y=d_1$ and move $z$ to the left (dotted arrow).
Since $y<z$, only $t$ gives $p$ at $d_1$ and only $u$ at $d_5$.
Both give $p$ at $d_2,d_3,d_4$ (shaded). Thus, this forward round makes
$p$ available throughout $J$.
\end{example}

\begin{theorem}\label{thm:block-characterization}
We have $M\reach M'$ if and only if some $\widehat H\in\chist(M,M')$ passes
both firing tests of \cref{eq:block-firing-tests}.
\end{theorem}
\begin{proof}
Suppose $M\reach M'$. By \cref{lem:contiguous,lem:homogeneous-blocks}, some run
from $M$ to $M'$ induces a histogram $H$ with at most $2k|T|-1$ blocks per gap.
By \cref{thm:histogram-reachability}, $H$ passes both tests of \cref{eq:finite-firing-tests}.
Compressing $H$ as in the proof of \cref{lem:compressed-state} gives
$\widehat H\in\chist(M,M')$ that passes both tests of \cref{eq:block-firing-tests}
by \cref{lem:endpoint-sufficiency}.

Conversely, suppose $\widehat H\in\chist(M,M')$ passes both tests. For sufficiently
large $n$, its uniform $n$-expansion $H_n$ satisfies the column balances
by the proof of \cref{lem:compressed-state} and both tests in
\cref{eq:finite-firing-tests} by \cref{lem:endpoint-sufficiency}.
\Cref{thm:histogram-reachability} then gives a run from $M$ to $M'$.
\end{proof}

\subsection{Encoding reachability with compressed histograms}\label{sec:compressed-encoding}

By \cref{thm:block-characterization}, it remains to encode the existence of
a compressed histogram passing both firing tests. We follow the construction
of \cref{sec:finite-encoding}, using types instead of individual data.

For each infinite gap, we introduce variables for up to $2k|T|-1$ block
summaries. Unused summaries have zero row totals and, by \cref{eq:block-arithmetic},
leave the cut balances unchanged. In a uniform expansion, they simply introduce
zero columns, which leave the compatible instances unchanged. Thus, by
\cref{lem:endpoint-sufficiency}, they preserve both firing tests.

\begin{theorem}\label{thm:horn-reachability}
Let $\D\in\{\Q,\N,\Z\}$. Given a net and a finite $\Gamma\subseteq \D$ whose gaps
are empty or infinite, one can construct in polynomial time a convex semi-linear Horn formula
$\Psi_\Gamma$ such that for all markings $M$ and $M'$ supported on $\Gamma$,
\(
 M\reach M' \iff
 \exists\boldsymbol z\,\Psi_\Gamma(M|_\Gamma,M'|_\Gamma,\boldsymbol z).
\)
\end{theorem}
\begin{proof}
The constraints defining $\chist(M,M')$ in \cref{sec:compressed-state}
already form a convex semi-linear Horn formula. To encode the firing tests,
we show that one round of the closure computation in \cref{sec:block-firing}
can again be implemented by a polynomial-size monotone circuit.

We reuse the circuit of \cref{sec:finite-encoding} with $|\Lambda|$ in place
of $m$. The three types of each block share the same active rows, determined
by the positivity of its row totals. By \cref{eq:block-straddle-types}, the
straddling supports at $F_J$ and $L_J$ are given by the incoming and outgoing
cut balances, respectively. Their union gives $S_{I_J}$, so each interior
straddling bit requires only an OR gate. Finally, we use the edge condition
of \cref{eq:block-intervening-types}. The circuit remains monotone, and its
size is polynomial since
\(
 |\Lambda|\leq|\Gamma|+3(|\Gamma|+1)(2k|T|-1).
\)

We can thus apply \cref{cor:circuit-closure} to both firing tests as in
\cref{sec:finite-encoding}. To specify the required outputs in
\cref{eq:finite-requirements}, we use $\boldsymbol h_g$ at each fixed datum $g$
and $\boldsymbol h_J$ at both ends of each block $J$. We set $y(p,I_J)=0$,
since \cref{eq:block-firing-tests} requires no availability at interior types.
Conjoining the resulting formulas with the constraints defining $\chist(M,M')$
gives $\Psi_\Gamma$. 
Correctness follows from \cref{thm:block-characterization}, and
the construction takes polynomial time.
\end{proof}

\begin{corollary}\label{cor:dense-ptime}
Over $\Q$, continuous reachability and nonnegative rational state-equation feasibility
are $\mathsf P$-complete.
\end{corollary}
\begin{proof}
Let $\Gamma=\data(M)\cup\data(M')$. Since all gaps are infinite over $\Q$,
\cref{thm:horn-reachability} gives a polynomial-time construction of a convex
semi-linear Horn formula for reachability. By \cref{lem:compressed-state},
the constraints defining $\chist(M,M')$ alone suffice for the state equation.
After fixing the marking variables to $M$ and $M'$, we can test satisfiability
of either formula in polynomial time~\cite[Thm.~3.3]{DBLP:conf/lics/BlondinH17/LogicsContReachability}.

For hardness, we adapt the logarithmic-space reduction of Fraca and
Haddad~\cite[Prop.~32]{DBLP:journals/fuin/FracaH15/ContReachability} from the
monotone circuit value problem~\cite{Goldschlager77}. To obtain hardness also
for the state equation, we make the resulting net acyclic. We replace the place
for each gate with one place per outgoing wire, so each successor of a true gate
can receive a full token. We use a single variable and add a fresh wire leaving
the output gate. Initially, each wire leaving a true source carries one token
of datum $\datum{0}$, and all other places are empty.
For each AND gate, a single transition consumes one token from every incoming
wire. For each OR gate, we introduce one transition per incoming wire, consuming
one token from that wire. In both cases, each transition produces one token
on every outgoing wire of the gate. We also give each wire a transition that
discards one token. By induction in topological order, a wire can carry a token
if and only if the gate it leaves evaluates to true. Thus, the marking consisting
of a single token of datum $\datum{0}$ on the output wire is reachable if and
only if the circuit evaluates to true.

The net is acyclic since its transitions follow the circuit order or simply
discard tokens. Hence we can realize any solution of the state equation by
firing the instances in topological order with their prescribed coefficients. Indeed, at each
place all production precedes all consumption, and the state equation ensures
that enough tokens are available.
\end{proof}

\section{The complexity of continuous reachability over discrete orders}\label{sec:discrete}

To apply \cref{thm:horn-reachability} over $\N$ and $\Z$, we add all integers
in finite gaps to the fixed data. The cost depends on how the data are encoded.

\begin{theorem}\label{thm:discrete-upper}
Over $\N$ and $\Z$, continuous reachability and nonnegative rational
state-equation feasibility are $\mathsf P$-complete for unary data and in
$\mathsf{EXPTIME}$ for binary data.
\end{theorem}
\begin{proof}
If both markings are empty, the empty run suffices. Otherwise, let $a$ and
$b$ be the least and greatest data occurring in $M$ or $M'$. Take
$\Gamma=[a,b]$ over $\Z$ and $\Gamma=[0,b]$ over $\N$. Block summaries
account for any data used outside $\Gamma$ in the infinite tails.

As in \cref{cor:dense-ptime}, we solve both problems in time polynomial in
the input size and $|\Gamma|$. Here $|\Gamma|$ is polynomial for unary data
and at most exponential for binary data. The same hardness reduction uses
only datum $\datum{0}$.
\end{proof}

With binary data, a finite gap may contain exponentially many integers.
As the next example shows, it may also require exponentially many blocks.

\begin{figure}[b]
\centering
\begin{tikzpicture}[petrinet,x=20mm,y=9mm,every label/.style={inner sep=2pt}]
\node[pnplace,label=left:$p$] (p) at (0,0) {};
\node[pntoken=1] at (p) {$\times 1$};
\node[pntrans,label=below:$t$] (t) at (1,0) {};
\node[pnplace,label=above:$c$] (c) at (2,0) {};
\node[pntrans,label=above:$u$] (u) at (3,0) {};
\node[pnplace,label=right:$q$] (q) at (4,0) {};
\draw[pnarc] (p) -- node[pnlabel,above] {$y$} (t);
\draw[pnarc] (t) -- node[pnlabel,above] {$x$} (c);
\draw[pnarc] (q) -- node[pnlabel,above] {$y$} (u);
\draw[pnarc] (u) -- node[pnlabel,above] {$x$} (c);
\draw[pnarc,rounded corners=3mm] (t.north) -- (1,1) --
  node[pnlabel,above] {$z$} (4,1) -- (q.north);
\draw[pnarc,rounded corners=3mm] (u.south) -- (3,-1) --
  node[pnlabel,below] {$z$} (0,-1) -- (p.south);
\end{tikzpicture}
\caption{The net of \cref{ex:integer-alternation}. As in \cref{ex:distance},
$x<y<z$ and each move produces $c_x$.}
\label{fig:integer-alternation}
\end{figure}
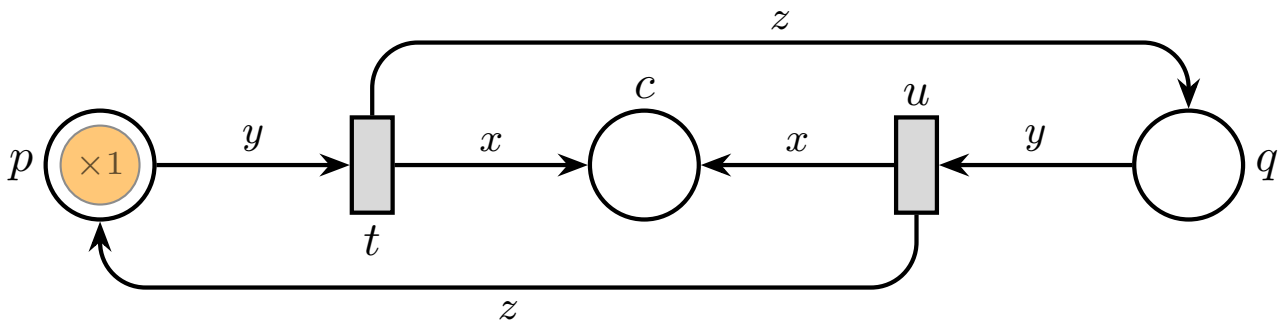

\begin{example}\label{ex:integer-alternation}
In \cref{fig:integer-alternation}, $t$ moves a token from $p_y$ to $q_z$ and $u$ from
$q_y$ to $p_z$. For $n\geq1$, put $b=2^n+1$ and $\Gamma=\{\datum{0},\datum{1},b\}$.
We ask whether $p_{\datum{1}}$ can reach $p_b+2^n c_{\datum{0}}$.

Take $n=2$, so $b=\datum{5}$. Suppose first that all firings have coefficient one.
Going directly from $p_{\datum{1}}$ to $q_{\datum{4}}$ adds one unit at $c$, whereas going
via $q_{\datum{2}}$ and $p_{\datum{3}}$ adds three. To get four units at $c$, we must
visit every intermediate integer, alternating $t$ and $u$.
If we split the unit, each fraction must do the same. In fact, every solution
$\Phi$ of the state equation satisfies
$\Phi(t(\datum{0},\datum{1},\datum{2}))=1$ and $\Phi(u(\datum{0},\datum{1},\datum{2}))=0$,
with the coefficients reversed for $(\datum{0},\datum{2},\datum{3})$.

At $\datum{2}$ the unit arrives via $t$ and leaves via $u$, so the active rows in the
histogram induced by $\Phi$ are $(t,z)$ and $(u,y)$. The roles of $t$ and $u$ reverse
at $\datum{3}$ and again at $\datum{4}$, giving three blocks. In general, this alternation
forces $2^n-1$ blocks in the gap.
\end{example}

Duplicating $t$ and $u$ in \cref{ex:integer-alternation} lets us split each
unit coefficient between two copies as $a$ and $1-a$ for any rational
$a\in[0,1]$. One such choice per coordinate gives a vector at each step.
We impose the same linear constraints on successive pairs of vectors.
We reduce from the following problem.

\subparagraph*{Iterated LP feasibility.}
The input consists of rational polytopes $\mathcal I,\mathcal F\subseteq[0,1]^d$
and $\mathcal R\subseteq[0,1]^d\times[0,1]^d$, given by explicit lists of linear
inequalities, and a positive integer $N$. All numbers are encoded in binary.
We ask if there are rational vectors
$\boldsymbol{u}^{(0)},\ldots,\boldsymbol{u}^{(N)}$ such that
\begin{equation}\label{eq:iterated-lp}
 \boldsymbol{u}^{(0)}\in\mathcal I,\qquad
 (\boldsymbol{u}^{(i-1)},\boldsymbol{u}^{(i)})\in\mathcal R\quad(1\le i\le N),\qquad
 \boldsymbol{u}^{(N)}\in\mathcal F.
\end{equation}
We prove the following
lemma in \cref{app:iterated-lp}, reducing from a problem concerning value iteration for Markov decision processes \cite{BalajiEtAl19}.

\begin{lemma}\label{lem:repeated-linear-feasibility}
Iterated LP feasibility is $\mathsf{EXPTIME}$-complete.
\end{lemma}

\subsection{Encoding iterated LP feasibility}\label{sec:discrete-clocks}

We use two variables $x<y$ and one place $q_j$ per coordinate $j$.
The transitions checking $\mathcal I$ produce $u^{(0)}_j$ units
of datum $\datum{2}$ at each $q_j$. To check
$(\boldsymbol{u}^{(i-1)},\boldsymbol{u}^{(i)})\in\mathcal R$, we consume the amounts
representing $\boldsymbol{u}^{(i-1)}$ at the datum assigned to $x$ and produce
those representing $\boldsymbol{u}^{(i)}$ at the datum assigned to $y$.
The order $x<y$ ensures that the datum increases, and we adapt the counting
argument of \cref{ex:integer-alternation} to force it to increase by exactly
one. Thus, reusing the same transitions at every iteration, we maintain the
invariant that $u^{(i)}_j$ is represented by the amount of datum
$i+2$ produced at $q_j$.

\begin{lemma}\label{lem:discrete-repeated-clock}
Given an instance of iterated LP feasibility, one can construct in polynomial time
an ordered data Petri net with two variables $x<y$ and markings $M,M'$ such
that over either $\N$ or $\Z$ the following are equivalent.
\begin{enumerate}
\item The linear program in \cref{eq:iterated-lp} is feasible.
\item The state equation from $M$ to $M'$ has a nonnegative rational solution.
\item $M\reach M'$.
\end{enumerate}
Given $\mathcal I,\mathcal R,\mathcal F$, the net is independent
of $N$ and the markings have binary size $\O(\log(N+1))$.
\end{lemma}

We illustrate the construction below and defer the proof to \cref{app:lp-net}.

\begin{figure}[b]
\centering
\begin{tikzpicture}[petrinet,x=7.2mm,y=6.85mm,baseline=(current bounding box.center),
 every label/.style={inner sep=1.5pt},font=\small,
 pnplace/.append style={minimum size=7.2mm},
 pntrans/.append style={minimum width=2.6mm,minimum height=6.4mm},
 pnarc/.style={-{Stealth[length=1.6mm]},thick},
 pnlabel/.append style={inner sep=1.7pt}]
\node[pntrans,label=above:$\bar A$] (Ac) at (0,0) {};
\node[pnplace,label=above:$r_a$] (ra) at (1.7,0) {};
\node[pntrans,label={[xshift=.4mm,yshift=3.7mm]above left:$A$}] (A) at (3.4,0) {};
\node[pnplace,label=above:$q$] (q) at (5.1,0) {};
\node[pntrans,label=above:$B$] (B) at (6.8,0) {};
\node[pnplace,label=above:$r_b$] (rb) at (8.5,0) {};
\node[pntrans,label={[xshift=-.4mm,yshift=3.7mm]above right:$\bar B$}] (Bc) at (10.2,0) {};
\node[pntrans,label={[xshift=-1.05mm,yshift=3.7mm]above right:$K$}] (K) at (11.65,0) {};
\node[pnplace,label=above:$r_1$] (rk) at (13.35,0) {};
\node[pnplace,label=above:$e$] (e) at (6.8,1.95) {};
\node[pnplace,label=below:$s$,minimum size=7.5mm] (s) at (6.8,-2.65) {};
\node[pntrans,label=below:$D$] (D) at (9.7,-2.65) {};
\node[pnplace,label=below:$c$] (c) at (12.5,-2.65) {};
\foreach \p/\t/\f in {ra/Ac/right,ra/A/left,rb/B/right,rb/Bc/left,rk/K/right}{
  \draw[pnarc] (\p) to[bend \f=29] node[pnlabel,above]{$x$} (\t);
  \draw[pnarc] (\t) to[bend \f=29] node[pnlabel,below]{$y$} (\p);
}
\foreach \p in {ra,rb,rk}{\node[pntoken=2] at (\p) {$\times 1$};}
\draw[pnarc] (q) -- node[pnlabel,above]{$x$} (A);
\draw[pnarc] (B) -- node[pnlabel,above]{$y$} (q);
\draw[pnarc] (e) -- node[pnlabel,above,pos=.49,yshift=4pt]{$4\cdot x$} (A.north);
\draw[pnarc] (e) -- node[pnlabel,above,pos=.49,yshift=4pt]{$4\cdot x$} (Bc.north);
\draw[pnarc,rounded corners=3mm] (K.north) -- (11.65,1.95) -- node[pnlabel,above]{$3\cdot x$} (e);
\draw[pnarc,rounded corners=3mm] (Ac.south) -- (0,-2.65) -- node[pnlabel,above]{$x$} (s);
\draw[pnarc] (A.south) -- node[pnlabel,below left,pos=.48]{$x$} (s);
\draw[pnarc] (B.south) -- node[pnlabel,right]{$x$} (s);
\draw[pnarc] (Bc.south) to[out=-132,in=43] node[pnlabel,above left,pos=.52]{$x$} (s.43);
\draw[pnarc,rounded corners=2.5mm] (K.south) -- (11.65,-1.12) -- node[pnlabel,below,pos=.23]{$x$} (s.17);
\draw[pnarc] (s) -- node[pnlabel,below]{$y$} (D.west);
\draw[pnarc] (D) -- node[pnlabel,above]{$x$} (c);
\end{tikzpicture}%
\hfill
{\small
\setlength{\arraycolsep}{4.1pt}%
\renewcommand{\arraystretch}{1.7}%
$\begin{array}{@{}lcc@{\hspace{10pt}}cc@{}}
 \text{Step} & x & y & q_x & q_y\\ \midrule
 \text{Initial} & \datum{1} & \datum{2} & - & 1/4\\
 \text{Iteration 1} & \datum{2} & \datum{3} & 1/4 & 1/2\\
 \text{Iteration 2} & \datum{3} & \datum{4} & 1/2 & 3/4\\
 \text{Final} & \datum{4} & \datum{5} & 3/4 & -
\end{array}$}
\caption{The net for $\mathcal R$ in \cref{ex:clock-layers}, with $x<y$.
An arc labelled $m\cdot x$ carries $m$ units of the datum assigned to $x$.
The last two columns give the amounts consumed at $q_x$ and produced at $q_y$.}
\label{fig:iteration}
\end{figure}

\begin{example}\label{ex:clock-layers}
Take $d=1$ and $N=2$, with $\mathcal I$, $\mathcal R$ and $\mathcal F$ given
by $4a=1$, $4b-4a=1$ and $4b=3$, respectively. The unique solution is
$u^{(0)}=1/4$, $u^{(1)}=1/2$, $u^{(2)}=3/4$. We need just one place $q$
to pass these values between steps, as shown in \cref{fig:iteration}.

The first iteration produces half a unit of datum $\datum{3}$ at $q$ and
the second consumes it. Since $q$ is initially and finally empty, the state
equation forces the two choices of $u^{(1)}$ to agree.

In \cref{fig:iteration}, each of $r_a,r_b,r_1$ starts with one unit of
datum $\datum{2}$ and must end with one of datum $\datum{4}$. Each transition
incident to one of these places consumes tokens of datum $x$ and returns
them to the same place with a larger datum $y$. We call this a \emph{move}.

To check the equation defining $\mathcal R$, we rewrite $4b-4a=1$ as
$4a+4(1-b)=3$. We introduce a place $e$ for this equation and a transition
$K$ to supply its constant term. Since only $K$ can move the unit at $r_1$,
it must fire with total coefficient one per iteration.

At iteration $i$, we set $x=i+1$ and $y=i+2$. We first fire $K$ with
coefficient one, moving the unit at $r_1$ and producing three units at $e_x$.
We then fire $A$ and $\bar A$ with coefficients $a=u^{(i-1)}$ and $1-a$,
respectively, moving the entire unit at $r_a$. In doing so, $A$ consumes
the $a$ units left at $q_x$ by the preceding step and $4a$ units at $e_x$.
Similarly, we fire $B$ and $\bar B$ with coefficients $b=u^{(i)}$ and $1-b$,
respectively, moving the entire unit at $r_b$. Transition $B$ produces $b$
units at $q_y$ for the next step, while $\bar B$ consumes $4(1-b)$ units at $e_x$.

Since $e$ is initially and finally empty, $A$ and $\bar B$ must consume
exactly the three units supplied by $K$ at $e_x$, enforcing $4a+4(1-b)=3$.
In the second iteration, for instance, $A$ consumes $4(1/2)=2$ units of
datum $\datum{3}$ at $e$ and $\bar B$ consumes the remaining $4(1-3/4)=1$
unit. This leaves $3/4$ units of datum $\datum{4}$ at $q$, as required by
$\mathcal F$.

To force moves to the next integer, we adapt the counting argument of
\cref{ex:integer-alternation}. A move from datum $j$ with coefficient $\alpha$
produces $\alpha$ units at $(s,j)$. Firing $D(\datum{0},j)$ with the same
coefficient transfers them to $(c,\datum{0})$. Moving $\alpha$ units from $\datum{2}$ to $\datum{4}$
via $\datum{3}$ thus contributes $2\alpha$ to the count, whereas moving them
directly contributes only $\alpha$. Each of $r_a,r_b,r_1$ can therefore
contribute at most two units over the $N=2$ iterations. The checks of
$\mathcal I$ and $\mathcal F$ each contribute two more, since one unit for
the variable and one for the constant move to the next integer. To reach
the target of $2+3\cdot 2+2=10$ units at $(c,\datum{0})$ and none at $s$,
the entire unit at each of $r_a,r_b,r_1$ must pass through $\datum{3}$.
\end{example}

In general, besides the $d$ places $q_j$, we use one place with two transitions
per LP variable (including slack variables), one place per equation and one
place with a single transition for the constants in each of $\mathcal I$,
$\mathcal R$ and $\mathcal F$. All three share $s,c$ and $D$.

\begin{theorem}\label{thm:discrete-complete}
With binary data over $\N$ or $\Z$, continuous reachability and nonnegative rational
state-equation solvability are $\mathsf{EXPTIME}$-complete even for two variables $x<y$.
\end{theorem}
\begin{proof}
Hardness follows from \cref{lem:repeated-linear-feasibility} via the encoding
of \cref{lem:discrete-repeated-clock}.\footnote{Unary-encoded arc
weights suffice even for exponentially large LP coefficients. For each equation,
use a place $e_i$ per bit position, a unit arc per set bit and doubling gadgets
$(e_{i+1})_x\leftrightarrow 2(e_i)_x$.}
\Cref{thm:discrete-upper} gives membership.
\end{proof}

\section{Conclusion}\label{sec:conclusion}
We proved that, in Petri nets with ordered data, continuous reachability is decidable in polynomial time over
the rationals, despite witnesses that may need exponentially many data. The key is
density: the data of a run can always be spread out, so that exponentially many columns
collapse into polynomially many blocks, each described succinctly by its totals and boundary cuts. Over the naturals and the integers, this freedom disappears. A bounded gap cannot be
widened, and with binary data it encodes an exponentially long computation, which makes
the problem EXPTIME-complete.

Several avenues remain. Beyond equality and order, Lasota's framework suggests studying other data domains~\cite{Lasota16}. As noted by Gupta et al.~\cite{DBLP:conf/fossacs/GuptaSAH19/ContReachabilityUDPN}, ordered data also bring continuous relaxations of timed-arc Petri nets within reach. Finally, continuous reachability serves as a cheap over-approximation in verification tools. A natural next step is to implement our algorithm and evaluating it on colored Petri nets whose data are only compared, such as the NEO model of the introduction.

\clearpage
\section*{Use of generative AI}
The main ideas and proof strategy for the dense-order result are due to the authors. Claude Opus~5.5
and GPT-6 family models in ChatGPT and Codex contributed technical steps and arguments. We used
these tools to develop and check the proofs, including the discrete lower bound, to prepare the
exposition and figures, to search the literature, and to review drafts. The authors take
responsibility for the correctness of the paper. To the best of our knowledge, we cite all previous work on
which our proofs build.

\bibliography{refs}

\clearpage
\appendix

\section{Counting intermediate data}\label[appendix]{app:distance}

\begin{example}\label{ex:distance-cuts}
Recall the net of \cref{ex:distance}, with its single transition
$t(x,y,z)\colon p_y\mapsto p_z+c_x$ and $x<y<z$.
We ask whether $p_{\datum{1}}$ can reach $p_b+2^n c_{\datum{0}}$
for $n\geq 0$ and $b>\datum{1}$.

Over $\Q$, even for $b=\datum{2}$, choose
$\datum{1}=d_0<d_1<\cdots<d_{2^n}=b$.
For $i=1,\ldots,2^n$ in order, fire $t(\datum{0},d_{i-1},d_i)$
with coefficient one. Each firing moves the unit at $p$ from $d_{i-1}$
to $d_i$ and adds one unit of color $\datum{0}$ at $c$.

We show that even a solution of the state equation requires at least
$2^n-1$ intermediate data. Fix such a solution. Every instance with positive coefficient assigns $\datum{0}$ to $x$, since nothing consumes tokens from $c$. Draw an
edge from the datum assigned to $y$ to that assigned to $z$, weighted by the
coefficient. The weights sum to $2^n$, the amount produced at $c$.

List in order all endpoints of positive edges together
with $\datum{1}$ and $b$. At a cut between consecutive values, sum the balance equations for $p$ on
the smaller side. All edges go from smaller to larger data, so the total weight crossing the cut is one if the cut
separates $\datum{1}$ from $b$ and zero otherwise. This also excludes edges outside $[\datum{1},b]$.
If there are $N$ cuts between $\datum{1}$ and $b$, summing their crossing weights gives
$N=\sum_e s_e w_e$, where edge $e$ has weight $w_e$ and crosses $s_e\geq1$ cuts.
Thus $N\geq\sum_e w_e=2^n$, so there are at least $2^n-1$ intermediate data.

Over the integers there are at most $b-1$ cuts. Conversely, if $b-1\ge 2^n$,
the above path fits between $\datum{1}$ and $b$. Thus this inequality
characterizes both state-equation solvability and reachability. For example, a unit firing from $\datum{1}$ to $\datum{3}$
crosses both integer cuts and produces one unit at $c$. Two unit firings via $\datum{2}$ cross
each cut once and produce two units at $c$. When $b-1=2^n$, the sum of the weights across all
integer cuts equals the amount produced at $c$. Every positive edge must then cross exactly one cut, so each firing moves to the
next integer. This is the count used in \cref{sec:discrete-clocks}.
\end{example}

\section{A column-by-column histogram scan}\label[appendix]{app:scan}
\begin{example}\label{ex:guide-scan}
In \cref{ex:stacked-histograms}, firing $t(\datum{0},\datum{1})$ and then
$u(\datum{1},\datum{2})$ with coefficient $1/2$ each takes
$M=\tfrac12 p_{\datum{0}}$ to $M'=\tfrac12 r_{\datum{2}}$.
Over $\Q$, we can enlarge the data set to
$E=\{\datum{0},\datum{1/2},\datum{1},\datum{2}\}$ by inserting a zero column at $\datum{1/2}$ in
each histogram. Neither firing assigns $\datum{1/2}$ to a variable. Even so, the scan detects that
the first firing assigns $x$ and $y$ on opposite sides of this datum. The diagram
shows which entries the scan reads as it advances to $\datum{1}$.

\begin{center}
\begin{tikzpicture}[histogram]
 \foreach \y in {-0.65,-1.95} {
  \draw[rounded corners=2pt,fill=black!6,draw=black!65]
   (0.5,\y-0.24) rectangle (2.6,\y+0.24);
  \draw[thick] (2.9,\y-0.22) -- (3.5,\y-0.22);
 }
 \foreach \y in {-1.3,-2.6} {
  \draw[dashed,fill=black!12,draw=black!65]
   (0.5,\y-0.24) rectangle (3.7,\y+0.24);
 }
 \node[anchor=east] at (0,0) {$d_j$};
 \foreach \x/\v in {1/0,2.1/{1/2},3.2/1,4.3/2}
  \node at (\x,0) {$\datum{\v}$};
 \draw (0.25,0.28) -- (0.25,-2.9);
 \draw (-1.45,-0.3) -- (4.65,-0.3);
 \foreach \y/\v in {-0.65/{(t,x)},-1.3/{(t,y)},
                    -1.95/{(u,x)},-2.6/{(u,y)}}
  \node[anchor=east] at (0,\y) {$\v$};
 \foreach \x/\y/\v in {
  1/-0.65/{1/2},2.1/-0.65/0,3.2/-0.65/0,4.3/-0.65/0,
  1/-1.3/0,2.1/-1.3/0,3.2/-1.3/{1/2},4.3/-1.3/0,
  1/-1.95/0,2.1/-1.95/0,3.2/-1.95/{1/2},4.3/-1.95/0,
  1/-2.6/0,2.1/-2.6/0,3.2/-2.6/0,4.3/-2.6/{1/2}}
  \node at (\x,\y) {$\v$};
\end{tikzpicture}
\end{center}
The rounded boxes group the entries in rows $(t,x)$ and $(u,x)$ strictly before
$\datum{1}$. The dashed boxes group those in rows $(t,y)$ and $(u,y)$ through $\datum{1}$. The prefix
inequality compares their sums. We underline the entries to add after this check.

Each transition has one pair of consecutive variables, $(x,y)$.
Write the two coordinates in the order $t,u$. At each datum subtract the entries
in rows $(t,y)$ and $(u,y)$ from the respective cut balances and check that both
straddling values are nonnegative. Then add the entries in rows $(t,x)$ and $(u,x)$.
{\small
\[
\begin{array}{c|ccccc}
 d_j & \text{cut before }\boldsymbol \cut_j & \text{subtract }\boldsymbol h_j^-
     & \text{straddling }\boldsymbol \straddle_j & \text{add }\boldsymbol h_j^+
     & \text{cut after }\boldsymbol \cut_{j+1}\\\hline
 \datum{0}   &(0,0)&(0,0)&(0,0)&(1/2,0)&(1/2,0)\\
 \datum{1/2} &(1/2,0)&(0,0)&(1/2,0)&(0,0)&(1/2,0)\\
 \datum{1}   &(1/2,0)&(1/2,0)&(0,0)&(0,1/2)&(0,1/2)\\
 \datum{2}   &(0,1/2)&(0,1/2)&(0,0)&(0,0)&(0,0)
\end{array}
\]}
At $\datum{1/2}$ no row is active, so $A_2=\emptyset$.
The straddling values $\boldsymbol \straddle_2=(1/2,0)$ give straddling support $S_2=\{(t,1)\}$.
Thus the graph allows $t(\datum{0},\datum{1})$ to span this column even though no variable can be assigned there.
At $\datum{1}$ the marked prefixes give $1/2-1/2=0$ for $t$ and $0-0=0$ for $u$.
Adding the underlined entries gives $\boldsymbol \cut_4=(0,1/2)$.

All straddling values are nonnegative, so every prefix inequality holds. The final zeros
check equality of the two row sums in each histogram. The column at $\datum{0}$ removes half
a unit from $p$, and the column at $\datum{2}$ adds half a unit at $r$. At $\datum{1}$,
the output of $t$ and the input of $u$ balance at $q$. The column at $\datum{1/2}$ also
has zero effect. These are precisely the changes from the initial marking to the final marking,
as required by \cref{lem:histogram-columns}.
\end{example}

\section{Computing the firing closures}\label[appendix]{app:finite-firing}
For completeness, we give here a formal analysis of the graph-construction-and-traversal algorithm sketched in the main body of the paper.

\lemFiniteFiringGraph*

\begin{proof}
Fix a round and let $C$ be the set of available pairs at its start.
By \cref{lem:histogram-compatibility}, full paths correspond exactly to
compatible instances with all inputs in $C$. A path from the first layer
to a vertex $v$ and a path from $v$ to the last layer concatenate to a
full path. Thus the vertices marked in both passes give precisely the
outputs added by the closure rule. Exchanging $\pre$ and $\post$ gives
the backward closure.

For each transition there are $km$ possible vertices and at most
$(k-1)m^2$ possible edges. Each vertex test checks at most
$|P|$ inputs and each edge test at most $m$ straddling values.
Thus one round over all $|T|$ transitions takes polynomial time in
$|P|$, $|T|$, $k$ and $m$. At most $|P|m$ rounds can add a new pair.

We can also compute $A_j$ and $S_j$ from $H$ in
polynomial time. Each straddling value in \cref{eq:prefix} is a sum
of at most $2m$ signed terms whose denominators have a product of
polynomial bit length.
\end{proof}

\section{Monotone circuits, least fixed points and firing tests}\label[appendix]{app:circuit-encoding}

\lemCircuitEncoding*

\begin{proof}
Use $x_i$ for input $i$. Introduce two variables $c_0,c_1$ and impose
$c_0=0$ and $c_1=1$. Use $c_b$ for every constant source labeled $b\in\{0,1\}$.
Give each AND or OR gate $g$ a variable $q_g$. If its predecessors have
variables $w_1,\ldots,w_\ell$, impose
{\small
\[
\begin{array}{lll}
 \mathrm{AND} & \posimp{q_g}{w_j} & (1\le j\le\ell),\\
 \mathrm{OR}  & \posimp{q_g}{s_g} & \text{where }s_g=\sum_{j=1}^{\ell}w_j .
\end{array}
\]}
For output vertex $o$ with variable $w$, impose $\posimp{y_o}{w}$.
The existentially quantified vector $\boldsymbol z$ consists of $c_0,c_1$,
the variables $q_g$ for all gates and the variables $s_g$ for OR gates.

Fix a satisfying assignment. We prove by induction in topological order
that every vertex whose variable is positive evaluates to true. This holds
for sources by construction. Suppose $q_g>0$. If $g$ is an AND gate, the
implications give $w_j>0$ for every $j$. If $g$ is an OR gate, then
$s_g>0$, so at least one $w_j$ is positive since all summands are nonnegative.
By induction, all predecessors in the first case and at least one in the
second evaluate to true. Thus $g$ evaluates to true in either case.
In particular, every output $o$ with $y_o>0$ is true.

Conversely, suppose every output $o$ with $y_o>0$ is true. We obtain a
satisfying assignment to $\boldsymbol z$ by setting $c_0=0$ and $c_1=1$,
assigning each $q_g$ the Boolean value of $g$ and each $s_g$ the indicated sum.

Scanning the graph takes logarithmic workspace and yields a constant
number of variable occurrences per vertex and edge.
\end{proof}

\corCircuitClosure*

\begin{proof}
By monotonicity the sets $F^r(U)$ increase and stabilize in at most $|S|$
rounds. Every fixed point of $Z\mapsto F(U,Z)$ contains each $F^r(U)$ by
induction, so $F^*(U)$ is the least fixed point.
Take $|S|$ copies of $F$ sharing the inputs for $U$. In the first,
label the sources for $Z$ by zero. In each later copy replace them by unary
OR gates, one per output of the previous copy. Apply \cref{lem:circuit-encoding}.
\end{proof}

\thmFiniteEncoding*

\begin{proof}
Introduce nonnegative rational variables for the entries of each $H_t$
and the straddling values $\straddle_j(t,i)$. Equate the row totals of each
$H_t$ and impose the equations defining $\straddle_j(t,i)$ in \cref{eq:prefix}.
This makes each $H_t$ a histogram. Add the column balances
in \cref{eqn:marking-change}.

For the forward closure take $S=P\times E$ in \cref{cor:circuit-closure}.
The inputs are $\supp{M}$, $A_j$ and $S_j$ for $1\le j\le m$. Given $Z\subseteq S$, form $C=Z\cup\supp{M}$.

For each transition $t$, the circuit computes both marks from
\cref{sec:finite-firing} in a table indexed by all $km$ possible vertices.
Write $a_v$ for the test that retains $v$ given $C$, and $b_{uv}$ for
the straddling test in \cref{eq:finite-intervening} on a possible edge
$u\to v$. Both tests are conjunctions of support and availability bits.
Let $L_v$ and $R_v$ record the marks in
the forward and backward passes. Set $L_v=a_v$ in the first layer
and $R_v=a_v$ in the last. For the other layers of each pass, use
\[
 L_v=a_v\land\bigvee_{u\to v}(L_u\land b_{uv}),\qquad
 R_v=a_v\land\bigvee_{v\to w}(b_{vw}\land R_w).
\]
Here the disjunctions range over all possible edges between consecutive
layers with increasing column indices. An empty conjunction is true
and an empty disjunction is false.

Thus both passes use only AND and OR gates. For each pair $(p,d_j)$,
take the disjunction of its membership in $C$ and the tests $L_v\land R_v$
over all vertices $v=(i,j)$ of transitions $t$ with $\post_t(p,x_i)>0$.
This gives a monotone circuit of polynomial size for one round, with
the same gates for every choice of $H$.

Starting from $Z=\emptyset$, the first round uses $C=\supp{M}$.
Thus round $r+1$ starts with $C=\fire_{\compat{H}}^r(M)$ and the
least fixed point is $\fire_{\compat{H}}^*(M)$.
To specify the pairs required in this closure, impose
\cref{eq:finite-requirements}. The sum in that equation is positive exactly when some positive entry requires $(p,d_j)$
as an input. By \cref{cor:circuit-closure}, requiring the closure to
contain $\supp{\boldsymbol y}$ thus expresses the forward test in
\cref{eq:finite-firing-tests}. For the backward test, start from $M'$
and exchange $\pre$ and $\post$ throughout, including in
\cref{eq:finite-requirements}.

Conjoin the two formulas with the histogram equations and column balances.
The two tests share the same histogram and straddling variables and use
separate auxiliary variables. Collect all variables except the marking
entries in $\boldsymbol z$. The equivalence follows from
\cref{thm:histogram-reachability}. Each circuit uses at most $|P|m$ rounds,
so the entire formula can be constructed in polynomial time.
\end{proof}

\section{Gap-contiguous rows}\label[appendix]{app:contiguous}

Recall that $\Gamma$ contains $\data(M)\cup\data(M')$ and that every
nonempty gap of $\Gamma$ is infinite.

\lemContiguous*

\begin{proof}
Let $\Phi$ be a solution of the state equation from $M$ to $M'$. To obtain
gap-contiguous rows, we treat each gap $G$ of $\Gamma$ meeting $\data(\Phi)$
in turn. Each step leaves all histogram columns outside $G$ unchanged.

Write $\data(\Phi)\cap G=\{d_1<\cdots<d_b\}$. Since $G$ is
infinite, we can choose $e_1<\cdots<e_{2b-1}$ in $G$. For each $j\in[0..b)$,
let $\iota_j\colon(\Gamma\cup\data(\Phi))\to\D$ map $d_i$ to $e_{i+j}$
and fix all other data. Write $\iota_j(\tau)$ for the instance obtained
by relabeling each datum of $\tau$. Set $\iota_j(\Phi)(\iota_j(\tau))=\Phi(\tau)$
for $\tau\in\supp{\Phi}$. Likewise, for a marking or effect $V$ supported
on $\Gamma\cup\data(\Phi)$, set $\iota_j(V)(p,\iota_j(d))=V(p,d)$ for each
$d$ in this set. In both cases all other entries are zero. This relabeling is linear.
Put $\Phi'=(1/b)\cdot\sum_{0\leq j<b}\iota_j(\Phi)$.

Fix a row $(t,i)$. Each positive entry at $d_\ell$ in the histogram of
$\Phi$ contributes to the entries at $e_\ell,\ldots,e_{\ell+b-1}$ in the
histogram of $\Phi'$. Since all coefficients are nonnegative, the positive
entries of this row in $G$ occupy exactly the union of these intervals of
columns. Every such interval contains $e_b$, so the union is empty or
consists of consecutive columns.

For each instance $\tau=t(a_1,\ldots,a_k)$, let $\Delta_\tau=\post_\tau-\pre_\tau$
be its effect at coefficient one. In terms of the matrix $\Delta$ in
\cref{eqn:marking-change}, we have $\Delta_\tau(p,a_i)=\Delta(p,(t,i))$ for
all $p\in P$ and $i\in[1..k]$. All other columns of $\Delta_\tau$ are zero.
We now verify \cref{eq:state} for $\Phi'$.
{\allowdisplaybreaks[1]
\begin{align*}
\sum_\tau \Phi'(\tau) \cdot \Delta_\tau
&= \frac{1}{b}\sum_{0 \leq j < b} \sum_\tau \iota_j(\Phi)(\tau) \cdot \Delta_\tau
&& \text{(by definition of $\Phi'$ and linearity)} \\
&= \frac{1}{b}\sum_{0 \leq j < b} \sum_{\tau} \Phi(\tau) \cdot \Delta_{\iota_j(\tau)}
&& \text{(by def. of $\iota_j(\Phi)$ and injectivity of $\iota_j$)} \\
&= \frac{1}{b}\sum_{0 \leq j < b} \sum_{\tau} \Phi(\tau) \cdot \iota_j(\Delta_\tau)
&& \text{(by $\iota_j(\Delta_\tau) = \Delta_{\iota_j(\tau)}$)} \\
&= \frac{1}{b}\sum_{0 \leq j < b} \iota_j\bigg(\sum_{\tau} \Phi(\tau) \cdot \Delta_\tau\bigg)
&& \text{(by linearity of $\iota_j$)} \\
&= \frac{1}{b}\sum_{0 \leq j < b} \iota_j(M' - M)
&& \text{(since $\Phi$ is a solution)} \\
&= \frac{1}{b}\sum_{0 \leq j < b} (M' - M) && \text{(as $\iota_j$ fixes $\Gamma$)} \\
&= M' - M.
\end{align*}}

It remains to consider the case where $\Phi$ is the rational Parikh image of a run $\rho = \alpha_1 \tau_1 \cdots \alpha_n \tau_n$. Let $\rho_j' = (\alpha_1 / b)\, \iota_j(\tau_1) \cdots (\alpha_n / b)\, \iota_j(\tau_n)$ and let $\rho' = \rho_0' \cdots \rho_{b-1}'$. Note that the rational Parikh image of $\rho'$ is $\Phi'$. For all $j \in [0..b)$, we have
\begin{alignat*}{3}
    (1/b) \cdot M
    &=\ && \iota_j((1/b) \cdot M)\ & \quad & \text{(as $\iota_j$ fixes $\Gamma$)} \\
    &\reachp{\rho_j'}\ && \iota_j((1/b) \cdot M') \\
    &=\ && (1/b) \cdot M'  & \quad & \text{(as $\iota_j$ fixes $\Gamma$)}.
\end{alignat*}
Consequently, we have $M \reachp{\rho'} M'$ as desired, since the following holds for all $j \in [0..b)$:
\[
((b-j)/b) \cdot M + (j/b) \cdot M' \reachp{\rho_j'}
((b-j-1)/b) \cdot M + ((j+1)/b) \cdot M'.\qedhere
\]
\end{proof}

\section{Firing tests on compressed histograms}\label[appendix]{app:transport}

\lemEndpointSufficiency*

\begin{proof}
We prove the two implications for the forward test. Exchanging $\pre$
and $\post$ and starting from $M'$ gives the reverse test.

\emph{From columns to types.}
Suppose $H$ has the fixed columns and block summaries of $\widehat H$ and passes
the forward test in \cref{eq:finite-firing-tests}.
Map fixed data to themselves, the first and last columns of $J$ to $F_J,L_J$
and the others to $I_J$. For blocks of length one use two maps, sending
each such column to $F_J$ in one and to $L_J$ in the other.

Each map preserves the active rows. It also preserves the variable order
in the sense of \cref{eq:block-intervening-types}, since only distinct
interior columns of the same block can have the same image.

Consider two consecutive assignments of a compatible instance of $t$,
to $x_i$ and $x_{i+1}$. In some decomposition the instance has positive
coefficient, so the cut balance for $(t,i)$ is positive at every boundary
between the assignments. At an intervening fixed datum the straddling value
is positive. If $F_J$ intervenes, the incoming cut balance of $J$ is positive.
If $L_J$ intervenes, the outgoing cut balance is positive.
Either gives $(t,i)\in S_{I_J}$ by
\cref{eq:block-straddle-types}. If $I_J$ intervenes and both assignments
lie in $J$, use \cref{eq:block-boundary} instead.
Thus the image of every compatible instance satisfies the edge condition.
As soon as the images of its inputs are available, its path appears in the graph. By induction,
every pair available on $H$ maps to a pair available in the same round on types.
The two maps together cover every pair required at fixed data and block
ends, so $\widehat H$ passes the forward test in \cref{eq:block-firing-tests}.

\emph{From types to columns.}
Let $R=|P||\Lambda|$ be the bound on the number of rounds on types.
Take $n>2Rk$ large enough for \cref{lem:block-expansion} in every block.
Write $H_n$ for the uniform $n$-expansion of $\widehat H$ and number the columns
within each block from $1$ to $n$.
A full path gives a compatible instance of $H_n$ for \emph{any} increasing
choice of distinct data within the indicated blocks, keeping fixed data unchanged.
In particular, we may move an assignment at $F_J$ or $L_J$ to an interior column.
All chosen entries stay positive. \Cref{eq:block-intervening-types} checks fixed data and entire blocks
skipped by an edge. If the edge enters $J$, the active row $(t,i+1)$
gives $(t,i)\in S_{F_J}\subseteq S_{I_J}$ by
\cref{eq:block-boundary,eq:block-straddle-types}. If it leaves $J$, the
active row $(t,i)$ gives $(t,i)\in S_{L_J}\subseteq S_{I_J}$. Within $J$ only
interior columns can intervene and either argument applies.

Each path assigns at most $k$ variables to any block. We reserve $k$ columns
per round on each side where other variables may occur.
We show by induction on $r\le R$ that a pair obtained after $r$ rounds on
types is available after $r$ rounds on $H_n$ at the same fixed datum, or
at \emph{every} column $d_j$ of its block in the following range.
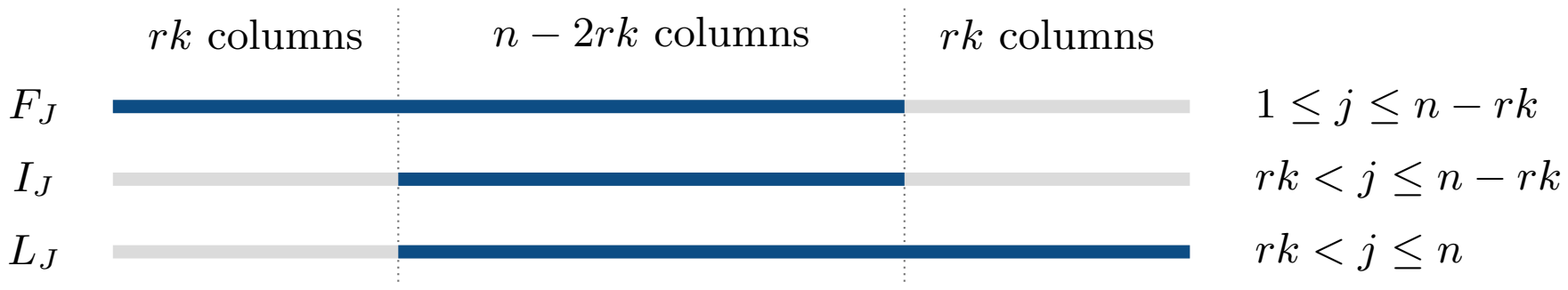
\begin{center}
\definecolor{graphblue}{RGB}{13,77,132}
\begin{tikzpicture}[x=8mm,y=-5.4mm,font=\small]
 \foreach \x/\lab in {1.325/rk,5/{n-2rk},8.675/rk}
   \node at (\x,0) {$\lab$ columns};
 \foreach \x in {2.65,7.35} \draw[thin,densely dotted,black!55] (\x,-.35)--(\x,3.44);
 \foreach \i/\lab/\a/\b/\range in
  {1/F/0/2.65/{1\le j\le n-rk},2/I/2.65/2.65/{rk<j\le n-rk},3/L/2.65/0/{rk<j\le n}}{
   \node at (-.73,\i) {$\lab_J$};
   \draw[black!14,line width=2.8pt] (0,\i)--(10,\i);
   \draw[graphblue,line width=2.8pt] (\a,\i)--(10-\b,\i);
   \node[anchor=west] at (10.45,\i) {$\range$};}
\end{tikzpicture}
\end{center}
\noindent
Initially only fixed data occur. Previously obtained pairs persist
since the ranges shrink. For a new pair in round $r+1$, take a full path
producing it. Keep all fixed data. If the output is in a block, assign
its variable to any prescribed column in its range for round $r+1$.
For every other variable assigned to
a block, use the middle columns $rk<j\le n-rk$ of that block. They belong
to all three ranges for round $r$. There is room to respect the order.
For $I_J$, the inequalities $(r+1)k<j\le n-(r+1)k$ leave at least $k$
middle columns on each side of $d_j$. For $F_J$ only the upper bound is
needed, as all other variables in $J$ follow this one. For $L_J$ only the
lower bound is needed. Each other block has at least $2k$ middle columns.

All inputs of the resulting instance are available by induction, so the
instance supplies the required pair. At round $R$ the ranges for $F_J$
and $L_J$ together cover the block. The test at both ends therefore gives
all pairs required by \cref{eq:finite-firing-tests} in the same expansion.
\end{proof}

\section{Iterated LP feasibility}\label[appendix]{app:iterated-lp}

\begin{proof}[Proof of \cref{lem:repeated-linear-feasibility}]
Expanding \cref{eq:iterated-lp} gives a linear program of at most exponential
size. Rational feasibility takes polynomial time in that size~\cite[Thm.~13.4]{Schrijver86},
giving membership in $\mathsf{EXPTIME}$.

For hardness we use the finite-horizon synchronized-reachability problem of
Balaji et al.~\cite[Sect.~2.1 and Thm.~9]{BalajiEtAl19}. A finite Markov
decision process has states $S$, a nonempty finite set $A(s)$ of actions at
each $s$, and rational probabilities $P(r\mid s,a)$ of moving to $r$ when
taking action $a$ at $s$. Starting at $s_0$, a policy chooses an available
action at each step. The goal is to be at state $g$ after exactly $N$ steps, with $N>0$
in binary. The problem asks whether some deterministic policy maximizing
the probability of success starts with the prescribed action $a_0\in A(s_0)$.
Ties are allowed.

To certify optimality, it suffices to bound the success probability of every
policy from above and give a policy starting with $a_0$ that attains the bound.
Index the vectors by the number $i$ of steps \emph{remaining}. We use
$\boldsymbol{u}^{(i)}=(w_i,m_i,c_i)$ with all entries in $[0,1]$. The variables
$w_i$ bound the optimal probabilities, starting with the goal at index zero.
The variables $m_i$ describe a policy taking $a_0$ first, starting at index
$N$. The single coordinate $c_i$ lets us compare what the policy achieves at
index zero with the bound at index $N$.

\subparagraph*{Bounding the optimum.}
Let $v_i(s)$ be the maximum success probability from $s$ with $i$ steps left.
Then $v_0(s)=\mathbf 1_{\{s=g\}}$. Conditioning on the first action and successor
state gives $v_i(s)=\max_{a\in A(s)}\sum_r P(r\mid s,a)v_{i-1}(r)$ for $i>0$.
In $\mathcal I$ impose $w_0=v_0$. In $\mathcal R$ impose the Bellman inequalities
\begin{equation}\label{eq:action-upper}
  w_i(s)\ \geq\ \sum_{r\in S}P(r\mid s,a)\,w_{i-1}(r)
       \qquad(s\in S,\ a\in A(s)).
\end{equation}
By induction, $w_i(s)\ge v_i(s)$ for every $i,s$.

\subparagraph*{Following the prescribed first action.}
For $i>0$, $m_i(s,a)$ represents the probability of being at $s$ and taking
$a$ with $i$ steps left. Write $d_i(s)=\sum_{a\in A(s)}m_i(s,a)$, also at $i=0$
where only the sums matter. In $\mathcal F$ set $m_N(s_0,a_0)=1$ and all other
entries of $m_N$ to zero. In $\mathcal R$ impose the occupancy measure
equations~\cite[Eq.~(1)]{ZiminNeu13}
\begin{equation}\label{eq:action-flow}
     d_{i-1}(r)=\sum_{s\in S}\sum_{a\in A(s)}P(r\mid s,a)\,m_i(s,a)
     \qquad(r\in S).
\end{equation}
Summing over $r$ shows that the total probability stays one. At $s$ with
$d_i(s)>0$ and $i>0$, choose $a$ with probability $m_i(s,a)/d_i(s)$, and
choose arbitrarily at states of probability zero. By \cref{eq:action-flow}
this policy has state probabilities $d_i$ at every index. It takes $a_0$ first
and succeeds with probability $d_0(g)$.

\subparagraph*{Comparing the ends.}
Complete the three lists with
\[
  c_0=d_0(g)\quad\text{in }\mathcal I,\qquad
  c_{i-1}=c_i\quad\text{in }\mathcal R,\qquad
  c_N=w_N(s_0)\quad\text{in }\mathcal F.
\]
Every feasible assignment satisfies
\[
  d_0(g)\ \leq\ \sum_{r\in S}P(r\mid s_0,a_0)\,v_{N-1}(r)
        \ \leq\ v_N(s_0)\ \leq\ w_N(s_0).
\]
The first inequality bounds what the policy can achieve after taking $a_0$.
The two extremes agree by the equations on $c_i$. Thus taking $a_0$ first
and then choosing a maximizing action at every state and time gives an
optimal deterministic policy.

Conversely, given an optimal deterministic policy starting with $a_0$, set $w_i=v_i$
and $c_i=v_N(s_0)$ for all $i$. Use the policy's joint state and action
probabilities for $m_i$ when $i>0$. At $i=0$ put the terminal probability of
each state in any one of its action entries and zero in the others. All these
values are rational and in $[0,1]$. They satisfy the three lists since the
terminal probability of $g$ is $v_N(s_0)$.

Each list has polynomial size and we copy $N$ in binary. The values in a
solution can nevertheless require exponentially many bits. If the sole action
at $s_0=g$ stays there with probability $1/2$ and otherwise goes to an absorbing
sink, then $c_0=2^{-N}$ has a reduced denominator of $N+1$ bits.
\end{proof}

\begin{example}
Let $N=2$ and let $a_0$ go to $g$, whose only action goes to an absorbing
sink. The other first action goes to $h$, whose only action reaches $g$
with probability $1/2$ and the sink otherwise. The flow starting with $a_0$
gives $c_0=d_0(g)=0$, while \cref{eq:action-upper} gives
$c_2=w_2(s_0)\ge w_1(h)\ge 1/2$. The repeated equality $c_{i-1}=c_i$ rules
out this first action.
\end{example}

\section{Encoding iterated LP feasibility with two variables}\label[appendix]{app:lp-net}

\begin{proof}[Proof of \cref{lem:discrete-repeated-clock}]
Clear denominators and put all variable terms on the left, choosing either
sign for equalities. Replace each term $-cv$ with $c>0$ by $c(1-v)$ and
add $c$ to the right. For instance, $4a-4b=-1$ gives $4a+4(1-b)=3$ in
\cref{ex:clock-layers}. The left-hand side is now nonnegative on the unit
cube, so we can replace any constraint with a negative right-hand side by
$0=1$. For an inequality with right-hand side $h\geq 0$, add $hw$ on the
left and replace $\leq$ by equality. A fresh $w\in[0,1]$ suffices since the
slack is at most $h$. Each equation now reads
$\sum_v(\alpha_v v+\beta_v(1-v))=h$ with $\alpha_v,\beta_v,h\in\N$.

\subparagraph*{Construction.}
Assign $\mathcal I,\mathcal R,\mathcal F$ the intervals $[1,2]$, $[2,N+2]$
and $[N+2,N+3]$, respectively. Within each list, give every variable $v$
a place $r_v$ with two transitions $T_v,\bar T_v$, using separate variables
for the two vectors in $\mathcal R$. Give each list one further place $r_1$
with a transition $K$ for its constants. Each of these transitions makes a
\emph{move} $r_x\mapsto r_y+s_x$ at its own place $r$. All lists share $s,c$
and the transition $D\colon s_y\mapsto c_x$.

For each equation introduce a place $e$. The transition $K$ of its list produces
$h$ units at $e_x$, and $T_v,\bar T_v$ consume $\alpha_v,\beta_v$ units there,
respectively. For each coordinate $j$ introduce a shared place $q_j$.
If $v$ is coordinate $j$ of the vector in $\mathcal I$ or the second vector
in $\mathcal R$, then $T_v$ produces one unit at $(q_j,y)$. For coordinate $j$
of the first vector in $\mathcal R$ or the vector in $\mathcal F$, it consumes
one unit at $(q_j,x)$.

For each $r$ with interval $[\ell_r,u_r]$, put one unit at $(r,\ell_r)$ in
$M$ and one at $(r,u_r)$ in $M'$. The only other nonzero entry is
$M'(c,\datum{0})=C=\sum_r(u_r-\ell_r)$. We use each list once and the
weights have polynomial bit length, so the construction takes polynomial time.
Only the endpoints and $C$ depend on $N$, giving markings of binary size
$\O(\log(N+1))$ for fixed lists.

\subparagraph*{From the state equation to a feasible assignment.}
Let $\Phi$ solve the state equation. By the balances at $c$ and $s$, the
total coefficient of $D$ is $C$, and so is that of all moves. Write
$a_\tau<b_\tau$ for the data of a move instance $\tau$. Multiplying the
balance at $(r,b)$ by $b$ and summing over all $r,b$ gives
\[
  \sum_{\tau\text{ a move}}\Phi(\tau)(b_\tau-a_\tau)
     =\sum_r(u_r-\ell_r)=C=\sum_{\tau\text{ a move}}\Phi(\tau).
\]
Since $b_\tau-a_\tau\geq 1$, every move of positive coefficient goes to the next integer.
Summing the balances at $r$ over data at most $b$ shows that the moves from
$b$ to $b+1$ at $r$ have total coefficient one if $\ell_r\leq b<u_r$ and
zero otherwise.

At each step in the interval of a list, $K$ has coefficient one and the coefficients
of $T_v,\bar T_v$ sum to one. Assign $v$ the coefficient of $T_v$ at that step.
The balance at $(e,b)$ gives the corresponding equation. For $0\leq i\leq N$,
the balance at $(q_j,i+2)$ equates the two choices of $u^{(i)}_j$.
Thus we obtain a solution of \cref{eq:iterated-lp}.

\subparagraph*{From a feasible assignment to a run.}
Extend a solution of \cref{eq:iterated-lp} to the slack variables. Process
$(b,b+1)$ for $b=1,\ldots,N+2$ in order, first for $\mathcal I$, then for
$N$ iterations of $\mathcal R$, and finally for $\mathcal F$. At each step
fire $K$ once at coefficient one, then $T_v,\bar T_v$ for each $v$ with
coefficients $v,1-v$, omitting zeros. Each $r$ of the current list holds
one unit of datum $b$ at the start of the step. The equations ensure that
$K$ supplies exactly the amounts needed at the equation places. Each input
at a shared place is supplied by the preceding step. Thus these firings are
enabled and leave each $r$ with one unit of datum $u_r$ after its last step.
For each move from $b$ to $b+1$, fire $D(\datum{0},b)$ with the same coefficient.
Since $b\geq 1$, this transfers all $C$ units from $s$ to $(c,\datum{0})$,
yielding $M'$. Finally, the rational Parikh image of any run from $M$ to
$M'$ solves the state equation.
\end{proof}

\end{document}